\documentclass[twocolumn,twocolappendix,amsmath]{aastex702}
\hypersetup{linkcolor=red, citecolor=blue, filecolor=magenta, urlcolor=cyan,
pdftitle={Depth-dependent Anisotropic Stellar Stretching in the Small Magellanic Cloud Revealed by Gaia DR4},
pdfauthor={Satoya Nakano},
pdfkeywords={Small Magellanic Cloud, Classical Cepheids, Gaia DR4, Stellar kinematics}}

\usepackage{graphicx}
\usepackage{amsmath}

\usepackage{CJKutf8}

\begin{document}
\begin{CJK*}{UTF8}{min}

\title{Depth-dependent Anisotropic Stellar Stretching in the Small Magellanic Cloud Revealed by Gaia DR4}

\correspondingauthor{Satoya Nakano}
\email{nakanosatoya@gmail.com}

\author[0009-0001-8036-7296]{Satoya Nakano (中野 覚矢)}
\affiliation{Independent Researcher, Japan}
\email{nakanosatoya@gmail.com}

\begin{abstract}
The stellar component of the Small Magellanic Cloud (SMC) has been strongly disturbed by its interactions with the Large Magellanic Cloud (LMC). Given the substantial line-of-sight extent of the SMC, its stellar populations may have experienced different gravitational perturbations depending on their spatial locations. However, how the strength of stellar stretching varies throughout its three-dimensional structure remains poorly understood. Here, we combine individual period--Wesenheit distances and Gaia DR4 proper motions for 4149 classical Cepheids to investigate the spatial variation of stellar stretching. We find anisotropic expansion in the sky plane, with major- and minor-axis stretching rates of 14.24~km~s$^{-1}$~kpc$^{-1}$ and 5.04~km~s$^{-1}$~kpc$^{-1}$, respectively. The major stretching axis has a position angle of $127.0^\circ$, close to the projected direction toward the LMC ($115.1^\circ$). The relative transverse motions of near- and far-side Cepheids reveal a second pattern of stretching in projection along the northeast--southwest direction, nearly perpendicular to the major stretching axis. Furthermore, the stretching rate along the projected LMC direction decreases systematically with increasing line-of-sight depth. Spatially matched near- and far-side samples exhibit stretching rates of 22.26~km~s$^{-1}$~kpc$^{-1}$ and 4.11~km~s$^{-1}$~kpc$^{-1}$, respectively, with the near-side rate approximately 5.4 times the far-side rate. This depth dependence persists when nonlinear sky-plane motions, pulsation-mode and period dependence, and observational systematics are considered. These results reveal spatially nonuniform stellar deformation within the SMC and provide new quantitative constraints on its dynamical response to interactions with the LMC.
\end{abstract}


\section{Introduction}
\label{sec:introduction}

The Small Magellanic Cloud (SMC) is a nearby dwarf galaxy whose stellar structure and kinematics have been strongly disturbed by its interaction with the Large Magellanic Cloud (LMC). Stellar observations reveal complex velocity gradients and anisotropic expansion that cannot be fully explained by simple disk rotation \citep{2018ApJ...864...55Z,2020MNRAS.495...98D,2021ApJ...910...36Z,2025ApJ...980...73D,2025ApJS..277...62N,2026A&A...710L..20V}. A recent analysis of hydrodynamical models illustrates how an LMC--SMC collision can disturb both the stellar and gaseous components of the SMC \citep{2026ApJ..1000...50R}, but the depth-resolved internal velocity field remains poorly constrained.

The SMC is also highly extended along the line of sight, with classical Cepheids spanning approximately 25--30~kpc in depth and exhibiting a non-planar spatial distribution \citep{2016AcA....66..149J,2017MNRAS.472..808R,2019MNRAS.489.3725D}. This substantial depth is important not only for reconstructing the galaxy's three-dimensional structure but also for interpreting its proper motions. Even if stars share the same three-dimensional systemic velocity, their observed proper motions depend on both distance and sky position. Consequently, simply subtracting a single systemic proper-motion vector can leave apparent residual motions that depend on stellar distance \citep{2021MNRAS.502.2859N,2024MNRAS.529.3858A,2025ApJ...985L...5N}. Individual distance estimates are therefore crucial for accurately removing the projected systemic motion and recovering internal transverse velocities. Cepheids are particularly useful in this regard because their well-established period--luminosity relations \citep{1908AnHar..60...87L,1912HarCi.173....1L} allow individual distance estimates, while period--Wesenheit (PW) relations reduce the effects of interstellar extinction \citep{1982ApJ...253..575M,2017MNRAS.472..808R}.

Using Gaia DR2 proper motions and individual Cepheid distances, \citet{2021MNRAS.502.2859N} found that nearer Cepheids move northeast relative to more distant ones. Using Gaia DR3, \citet{2025ApJ...985L...5N} showed that the near- and far-side Cepheids move in opposite directions along the northeast--southwest axis. They also identified divergent internal proper motions between the northwestern and southeastern regions, as well as a large-scale northwest--southeast radial-velocity gradient. The northwest--southeast stretching is broadly aligned with the direction toward the LMC, located southeast of the SMC. However, it remains unclear whether the strength of this stretching differs between the near and far sides of the SMC. This depth dependence provides a way to quantify the spatial variation of the internal velocity field beyond the mean motions of the near- and far-side populations.

Gaia Data Release 4 (DR4; see \citealt{2026arXiv261203167H} for the astrometric solution), based on 66 months of observations compared with 34 months for DR3 \citep{2023A&A...674A...1G}, substantially improves the astrometric precision available for studies of the Magellanic Clouds. Using Gaia DR4, \citet{2026arXiv261204025G} demonstrate the reduction of scanning-law-induced systematics and reveal an approximately radial expansion of the SMC. The improved astrometric precision also provides an opportunity to investigate higher-order spatial variations in the stellar velocity field, particularly how the strength of expansion varies throughout the three-dimensional structure of the SMC.

Here we use Cepheid PW distances and Gaia DR4 proper motions to quantify the two directional motion patterns within a common transverse velocity-field framework and measure how the stretching rate along the projected LMC direction varies with line-of-sight depth. We test alternative sky-plane velocity fields and observational systematics to assess the inferred depth dependence. Our analysis focuses on the two transverse velocity components as functions of three-dimensional position. We also compare the principal results with those obtained using Gaia DR3 to assess the scientific advances afforded by DR4 (Appendix~\ref{app:dr3_dr4_comparison}).

\begin{figure*}[!t]
\centering
\includegraphics[width=0.83\textwidth]{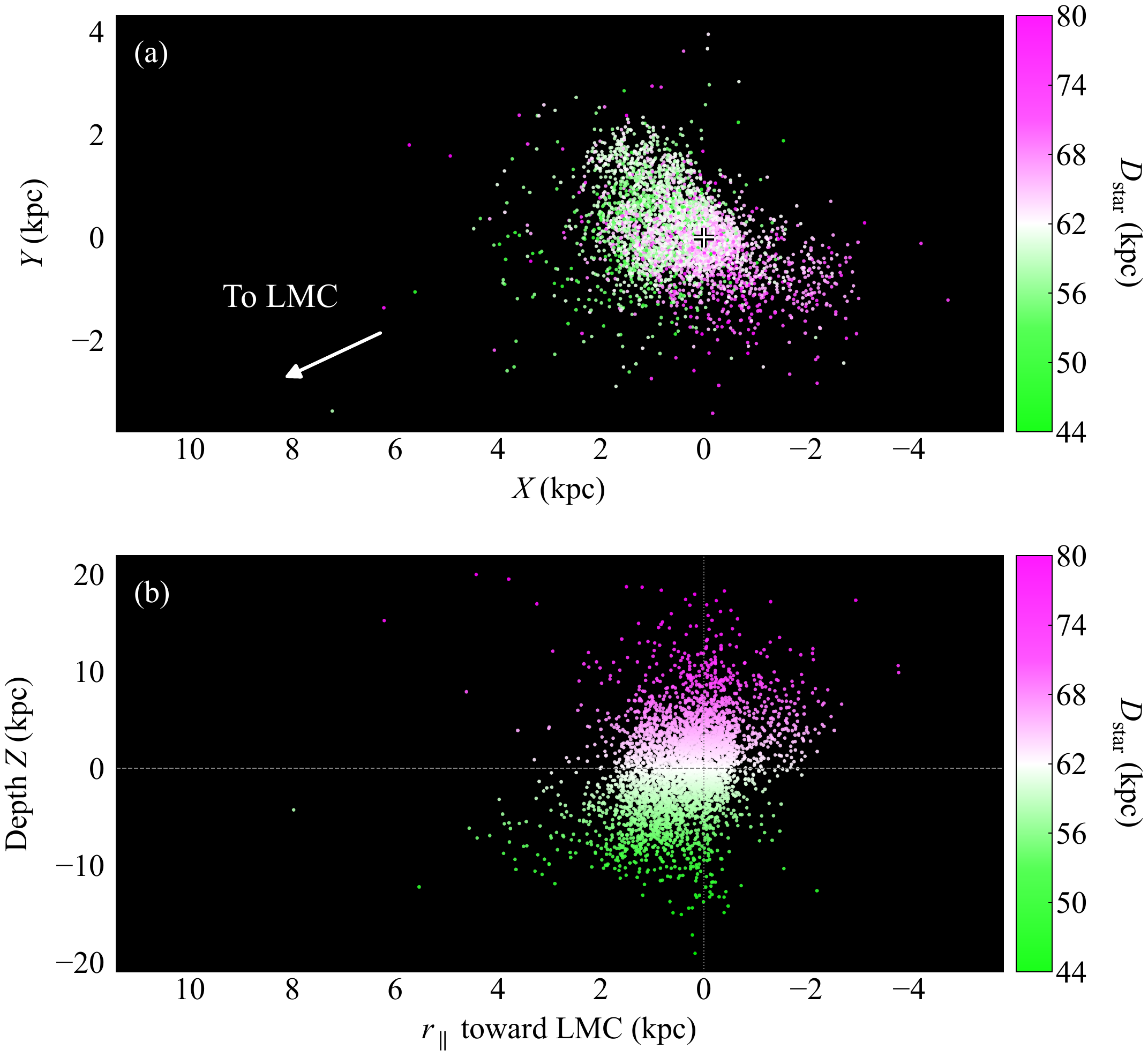}
\caption{Physical positions of the 4149 classical Cepheids in the $(X,Y)$ plane (a) and the $(r_{\parallel},Z)$ plane (b), colored by individual PW distance $D_{\mathrm{star}}$. The coordinates $X$ and $Y$ increase eastward and northward, respectively (Equation~\ref{eq:coordinates}); panel (a) has equal physical scales on both axes, with east to the left. The cross marks the adopted SMC center, and the arrow points toward the projected LMC direction. In (b), positive $r_{\parallel}$ points toward the projected LMC direction, and $Z<0$ denotes the near side of the reference plane. The horizontal axes have identical numerical ranges but represent different spatial coordinates.}
\label{fig:spatial_depth}
\end{figure*}

\section{Data and Sample Selection}
\label{sec:data}

\subsection{Classical Cepheids and Period--Wesenheit Distances}
\label{subsec:cepheids}

The parent sample contains 4793 classical Cepheids from the VISTA Survey of the Magellanic Clouds (VMC; \citealt{2011A&A...527A.116C}) catalog of \citet{2017MNRAS.472..808R}. We combine its near-infrared photometry and pulsation periods with $V$-band photometry from the Optical Gravitational Lensing Experiment (OGLE; \citealt{2015AcA....65..297S}) and derive distances from the PW relations of \citet{2017MNRAS.472..808R}.

To reduce the effect of extinction when estimating distances, we adopt the optical--near-infrared Wesenheit magnitude
\begin{equation}
W(V,K_{\mathrm{s}})=K_{\mathrm{s}}-0.13(V-K_{\mathrm{s}}),
\label{eq:wesenheit}
\end{equation}
where $K_{\mathrm{s}}$ is the intensity-averaged magnitude and the color term reduces the effect of extinction under the adopted reddening law. For each star, we define the PW residual relative to the calibrated relation as
\begin{equation}
\Delta W_i=W_i(V,K_{\mathrm{s}})-(\alpha_m\log P_i+\beta_m),
\label{eq:pw_residual}
\end{equation}
where $P_i$ is the pulsation period in days, and $\alpha_m$ and $\beta_m$ are the PW coefficients (the subscript $m$ denotes the adopted pulsation-mode and period group) given in Table~3 of \citet{2017MNRAS.472..808R}. We retain their separate relations for fundamental-mode Cepheids with $\log P<0.47$ and $\log P\geq0.47$, as well as for first- and second-overtone pulsators.

A positive residual corresponds to a fainter star than predicted by the reference relation and hence to a larger inferred distance; a negative residual indicates a smaller distance. Treating this residual as a relative distance modulus, we obtain
\begin{equation}
D_{\mathrm{star},i}=D_{\mathrm{SMC}}\,10^{\Delta W_i/5},
\label{eq:pw_distance}
\end{equation}
where $D_{\mathrm{star},i}$ denotes the PW distance estimate of star $i$. We retain the reference distance $D_{\mathrm{SMC}}=62.0$~kpc adopted by \citet{2025ApJ...985L...5N}, close to the $62.44$~kpc distance from late-type eclipsing binaries \citep{2020ApJ...904...13G}. The PW coefficients are unchanged from \citet{2017MNRAS.472..808R}, who adopted 63~kpc. This choice uniformly rescales the heliocentric PW distances by a factor of $62/63$ relative to their adopted distance scale.

Of the 4793 Cepheids in the VMC catalog, 290 multimode pulsators are outside the adopted PW relations, and another 167 objects have invalid $V$ photometry. We apply iterative $3.5\sigma$ clipping to the PW residuals of the remaining 4336 Cepheids, separately for the four pulsation-mode groups, rejecting 90 outliers and retaining 4246 Cepheids for subsequent analysis.

We propagate the reported $K_{\mathrm{s}}$-band errors, assuming a $V$-band uncertainty of 0.02~mag and an effective PW scatter of 0.05~mag (Appendix~\ref{app:distance_errors}). This separates the adopted individual distance errors from the full PW residual dispersion, which also includes the physical depth of the SMC.

We use $W(V,K_{\mathrm{s}})$ as the primary distance indicator and examine the alternative $W(J,K_{\mathrm{s}})$ relation of \citet{2017MNRAS.472..808R} as a robustness test. The sky position and line-of-sight depth of the final astrometric sample are shown in Figure~\ref{fig:spatial_depth}.

\subsection{Gaia Astrometry and Sample Selection}
\label{subsec:gaia}

We use proper motions and their two-dimensional covariance matrices from Gaia DR4 \citep{2016A&A...595A...1G,2026arXiv261206191G,2026arXiv261203167H,2026arXiv261202792F}. Distances are derived from the PW relations rather than Gaia parallaxes.

We cross-match the 4246 PW-selected OGLE Cepheids with Gaia DR4, using an initial positional search radius of $2\arcsec$ and a final separation criterion of $0.5\arcsec$ after propagating the Gaia positions from their reference epoch J2017.5 to the assumed epoch J2000.0 of the OGLE coordinates. We use the official DR3--DR4 counterpart information to resolve multiple positional candidates and recover additional counterparts with unchanged source identifiers, subject to the positional and one-to-one matching criteria. This yields 4200 accepted matches, leaving 46 targets unresolved.

We require RUWE below 1.4, valid positive-definite proper-motion covariance matrices, and a false \texttt{unreliable\_astrometry} flag. All 4200 accepted counterparts have finite proper motions and valid positive-definite proper-motion covariance matrices. The RUWE cut removes 51 stars; the reliability flag removes no additional stars. These cuts leave 4149 Cepheids. Unlike clipping on proper motion, these cuts do not explicitly reject stars on the basis of their velocity. The likelihood reduces the influence of large velocity residuals (Section~\ref{subsec:likelihood}). The median propagated distance uncertainty of the final sample is 1.45~kpc, excluding uncertainties in the PW calibration coefficients (Appendix~\ref{app:distance_errors}).

For the 3912 Cepheids common to the final DR3 and DR4 samples, the median formal proper-motion uncertainties in the eastward and northward components decrease from $(0.066,0.061)$~mas~yr$^{-1}$ to $(0.023,0.021)$~mas~yr$^{-1}$ (Appendix~\ref{app:dr3_dr4_comparison}).

Of the 4149 Cepheids, 461 have valid radial velocities from the single-star spectroscopic processing of Gaia DR4, of which 92 also have mean radial velocities available in the Gaia DR4 Cepheid catalog \citep{2026arXiv261203559R}. These radial velocities are used only in supplementary joint fits to test the robustness of the transverse velocity field (Appendix~\ref{app:joint_rv}).

\section{Methods}
\label{sec:methods}

\subsection{Reference Frame and Perspective Corrections}
\label{subsec:coordinates}

To measure velocity gradients in physical units, we convert angular positions and individual stellar distances into Cartesian offsets from the Cepheid distribution center \citep{2017MNRAS.472..808R}, $(\alpha_{\mathrm{cep}},\delta_{\mathrm{cep}})=(12.54^\circ,-73.11^\circ)$, at $D_{\mathrm{SMC}}=62.0$~kpc. The $X$ and $Y$ axes point eastward and northward, respectively, and $Z$ increases away from the observer along the line of sight to this center.

Let $\boldsymbol{r}_i$ be the unit vector toward a Cepheid, and let $\boldsymbol{r}_0$, $\boldsymbol{e}_0$, and $\boldsymbol{n}_0$ be the line-of-sight, eastward, and northward unit vectors at the center. At the estimated distance, the stellar coordinates are
\begin{align}
X_i &= D_{\mathrm{star},i}(\boldsymbol{r}_i\cdot\boldsymbol{e}_0), \nonumber\\
Y_i &= D_{\mathrm{star},i}(\boldsymbol{r}_i\cdot\boldsymbol{n}_0), \nonumber\\
Z_i &= D_{\mathrm{star},i}(\boldsymbol{r}_i\cdot\boldsymbol{r}_0)-D_{\mathrm{SMC}}.
\label{eq:coordinates}
\end{align}
This extends the orthographic projection used by \citet{2025ApJ...985L...5N} to physical positions. With the same center, the dimensionless orthographic coordinates are
\begin{align*}
x_i &= \cos\delta_i\sin(\alpha_i-\alpha_{\mathrm{cep}}),\\
y_i &= \sin\delta_i\cos\delta_{\mathrm{cep}}
-\cos\delta_i\sin\delta_{\mathrm{cep}}\cos(\alpha_i-\alpha_{\mathrm{cep}}).
\end{align*}
The relation to our physical coordinates is exactly
\begin{equation*}
X_i=D_{\mathrm{star},i} x_i,\qquad Y_i=D_{\mathrm{star},i} y_i.
\end{equation*}
Thus, stars at the same angular offset can have different physical offsets if their distances differ. The depth is $Z_i=D_{\mathrm{star},i}\cos\psi_i-D_{\mathrm{SMC}}$, where $\psi_i$ is the angular separation from the center. Negative and positive $Z$ denote the near and far sides of the reference plane. All three physical coordinates are in kpc. Figure~\ref{fig:spatial_depth}(a) shows the individual-distance physical offsets $X$ and $Y$. Angular coordinates are retained for spatial matching and spatial validation.

To isolate internal motions, we account for the proper motion produced by the systemic velocity at each star's position and distance, rather than subtracting a single mean proper-motion vector. The angular motion produced by a given velocity depends on distance and viewing direction (see also \citealt{2021A&A...649A...7G}). The systemic radial velocity also produces apparent contraction or expansion across the sky (the perspective effect).

We adopt the systemic proper motion $(\mu_{\alpha*,0},\mu_{\delta,0})=(0.734,-1.237)$~mas~yr$^{-1}$ from \citet{2021MNRAS.502.2859N}, reversing their westward component, and the systemic radial velocity of $150.25$~km~s$^{-1}$ from \citet{2025ApJ...985L...5N}. Here $\mu_{\alpha*}=\dot\alpha\cos\delta$ is the eastward proper-motion component. The systemic velocity is projected into each star's local astrometric basis and converted to proper motion at its distance (Appendix~\ref{app:pm_projection}). We fit constant offsets in the internal transverse velocity to accommodate a difference between the adopted systemic motion and that of the sample.

In the primary analysis, we fit the two internal velocity components along the fixed $X$ and $Y$ axes as functions of three-dimensional position, projecting them onto each star's local astrometric basis.

\subsection{Affine Velocity Field and Principal Stretching Rates}
\label{subsec:affine}

We first describe the mean velocity field without assuming expansion or rotation. In a one-dimensional affine field $v_X=a_X+bX$, two stars separated by $\Delta X$ have a model velocity difference $b\Delta X$. A positive $b$ implies increasing separation, and a negative $b$ decreasing separation. Thus $b$ is a stretching rate (km~s$^{-1}$~kpc$^{-1}$), not an individual stellar velocity.

We generalize this description to two velocity components and three spatial coordinates using an affine model,
\begin{equation}
\boldsymbol{v}_{\perp}
=
\boldsymbol{a}
+
\mathbf{G}
\begin{pmatrix}
X\\Y\\Z
\end{pmatrix},
\label{eq:affine}
\end{equation}
where $\boldsymbol{v}_{\perp}=(v_X,v_Y)^{\mathsf T}$, $\boldsymbol{a}$ contains two constant velocity offsets, and $\mathbf{G}$ is a free $2\times3$ spatial velocity-gradient matrix,
\begin{equation}
\mathbf{G}=
\begin{pmatrix}
G_{XX} & G_{XY} & G_{XZ}\\
G_{YX} & G_{YY} & G_{YZ}
\end{pmatrix}.
\label{eq:gradient_tensor}
\end{equation}
Equivalently, the two velocity components are
\begin{align*}
v_X &= a_X+G_{XX}X+G_{XY}Y+G_{XZ}Z,\\
v_Y &= a_Y+G_{YX}X+G_{YY}Y+G_{YZ}Z.
\end{align*}
Each coefficient describes how one velocity component varies with position at fixed values of the other coordinates. For instance, $G_{XX}$ measures the eastward velocity gradient from west to east, and $G_{XZ}$ measures the eastward velocity gradient from the near to the far side. The freely fitted coefficients allow expansion, compression, shear, rotation about the central line of sight, and relative motions between depths. The model provides a first-order kinematic description of the mean motions.

The four coefficients associated with $X$ and $Y$ form the sky-plane gradient matrix $\mathbf A$. Two stars at the same depth, separated by distance $d$ along a unit vector $\boldsymbol u$, have a model relative velocity along their separation of $d\,\boldsymbol u^{\mathsf T}\mathbf A\boldsymbol u$. The antisymmetric part describes rotation in this plane and does not change their separation. We therefore measure stretching using the symmetric part,
\begin{equation}
\mathbf{E}
=
\frac{1}{2}
\left(\mathbf{A}+\mathbf{A}^{\mathsf T}\right),
\qquad
\mathbf{A}=
\begin{pmatrix}
G_{XX} & G_{XY}\\
G_{YX} & G_{YY}
\end{pmatrix}.
\label{eq:strain_tensor}
\end{equation}
The stretching rate in direction $\boldsymbol u$ is $\boldsymbol u^{\mathsf T}\mathbf E\boldsymbol u$. The eigenvalues $\lambda_1\geq\lambda_2$ give its maximum and minimum values, and the eigenvectors give the corresponding axes. Positive eigenvalues indicate expansion; unequal values indicate anisotropy. Position angles are measured eastward from north.

We separately characterize how transverse velocity changes with line-of-sight depth at fixed $X$ and $Y$,
\begin{equation}
\boldsymbol{g}_Z
=
\frac{\partial\boldsymbol{v}_{\perp}}{\partial Z}
=
\begin{pmatrix}
G_{XZ}\\G_{YZ}
\end{pmatrix}.
\label{eq:depth_gradient}
\end{equation}
The vector $\boldsymbol g_Z$ describes the change in mean transverse velocity per unit depth toward the far side at fixed $X$ and $Y$. Stars at different depths can have different mean transverse velocities even if the stretching rate is independent of depth. The affine model separates the sky-plane stretching from the variation in transverse velocity with depth, thereby quantifying the two directional motion patterns reported by \citet{2025ApJ...985L...5N}.

\subsection{Depth-dependent Stretching along the LMC Direction}
\label{subsec:depth_model}

Although the affine model permits different mean velocities at different depths, its sky-plane stretching rates are constant. We now ask whether stars with the same physical separation move apart at different rates on the near and far sides. We focus on the projected SMC--LMC direction, close to the previously reported northwest--southeast stretching axis.

We extend the affine velocity field by introducing a term proportional to both depth and position along the projected LMC direction,
\begin{equation}
\boldsymbol{v}_{\perp}
=
\boldsymbol{a}
+\mathbf{G}
\begin{pmatrix}
X\\Y\\Z
\end{pmatrix}
+hZr_{\parallel}\boldsymbol{u}_{\mathrm{LMC}},
\label{eq:depth_model}
\end{equation}
where $\boldsymbol{u}_{\mathrm{LMC}}$ is the unit vector along the projected LMC direction and
\begin{equation}
r_{\parallel}
=
\boldsymbol{u}_{\mathrm{LMC}}\cdot
\begin{pmatrix}
X\\Y
\end{pmatrix}.
\end{equation}
We fix the projected LMC direction at a position angle of $115.071^\circ$, measured eastward from north. The coordinate $r_{\parallel}$ is positive toward the LMC and negative in the opposite direction. Multiplication by $r_{\parallel}$ makes the added velocity vary with position along this axis, while multiplication by $Z$ allows the strength of this variation to differ between depths.

Defining $v_{\parallel}=\boldsymbol{u}_{\mathrm{LMC}}\cdot\boldsymbol{v}_{\perp}$, the stretching rate along the projected LMC direction becomes
\begin{equation}
S_{\mathrm{LMC}}(Z)
=
\frac{\partial v_{\parallel}}{\partial r_{\parallel}}
=
S_0+hZ,
\label{eq:strain_depth}
\end{equation}
where $S_0=\boldsymbol{u}_{\mathrm{LMC}}^{\mathsf T}\mathbf{A}\boldsymbol{u}_{\mathrm{LMC}}$ is the rate at $Z=0$. The partial derivative with respect to $r_{\parallel}$ is evaluated at fixed $Z$ and fixed perpendicular sky-plane coordinate. The coefficient
\begin{equation}
h=
\frac{\partial}{\partial Z}
\left(
\frac{\partial v_{\parallel}}{\partial r_{\parallel}}
\right)
\label{eq:h_definition}
\end{equation}
has units of km~s$^{-1}$~kpc$^{-2}$ and measures the change in stretching rate per unit depth, rather than the change in mean velocity per unit depth.

For $h=0$ the rate is independent of depth, whereas negative and positive $h$ indicate higher stretching rates on the near and far sides, respectively. This one-parameter extension quantifies the directional depth dependence through an effective gradient $h$ over the sampled depth range. It isolates the depth dependence of stretching along the projected LMC direction rather than describing a general depth-dependent sky-plane velocity-gradient tensor.

\subsection{Proper-motion Likelihood and Distance Marginalization}
\label{subsec:likelihood}

We determine the parameters of the velocity fields defined above by fitting the two observed Gaia proper-motion components of each Cepheid. Converting the observed proper motions to transverse velocities using a single PW distance estimate would introduce correlated errors in velocity and position, since both quantities depend on distance. Instead, for a given set of model parameters and a trial distance $D$, we calculate the stellar coordinates, evaluate the internal transverse velocity, and project the systemic and internal velocities onto the star's local astrometric basis. We then convert these velocities into predicted proper motions at the same distance (Appendix~\ref{app:pm_projection}).

We describe the scatter of individual Cepheids about the mean velocity field by an isotropic Gaussian intrinsic transverse velocity dispersion $\sigma_{\mathrm{int}}$ along each of the fixed $X$ and $Y$ axes, fitted jointly with the velocity-field parameters. At each trial distance, we evaluate the probability density of the observed proper-motion pair using a bivariate Gaussian centered on the predicted pair. Its covariance includes the projected intrinsic velocity dispersion and the Gaia measurement uncertainties, including the reported correlation between the two proper-motion components.

To reduce the influence of unusually large residuals without additional proper-motion clipping, we replace this single Gaussian with a mixture of two Gaussians centered on the same predicted proper motion. The narrower component describes the main scatter about the velocity field, while the broader component accommodates large residuals. We assign fixed weights of $1-\epsilon=0.97$ and $\epsilon=0.03$ to the narrower and broader components, respectively. Before projection into proper-motion space, the velocity dispersion in each of the $X$ and $Y$ components of the broader distribution is
\begin{equation*}
\sqrt{\sigma_{\mathrm{int}}^2+\sigma_{\mathrm{out}}^2},
\qquad \sigma_{\mathrm{out}}=120~\mathrm{km\,s^{-1}}.
\end{equation*}
Both Gaussian components include the same Gaia measurement covariance. The fixed mixture fraction and additional dispersion are settings of the outlier treatment, not measured properties of the SMC. Every star contributes through both components; the mixture neither rejects a fixed fraction of stars nor identifies distinct stellar populations.

To account for the uncertainty in each PW distance, we approximate the distribution of possible distances by a Gaussian with mean $D_{\mathrm{star},i}$ and standard deviation $\sigma_{D,i}$ (Appendix~\ref{app:distance_errors}). We integrate the proper-motion likelihood over this distance distribution rather than evaluating it only at the PW estimate. Five-point Gauss--Hermite quadrature approximates this integral by evaluating the likelihood at five prescribed distances, determined by the PW estimate and its uncertainty, and summing the values with the corresponding quadrature weights. At each of these distances, we recalculate the stellar coordinates, predicted proper motions, and total proper-motion covariance matrices. No additional spatial-density prior is imposed.

Finally, we maximize the sum of the logarithms of these distance-marginalized likelihoods over all Cepheids. This determines the velocity-field coefficients and $\sigma_{\mathrm{int}}$ simultaneously; the individual distances are integrated over, not fitted as free parameters. We use the same likelihood prescription and distance integration for all principal models. The full formulation is given in Appendix~\ref{app:mixture_likelihood}.

\subsection{Model Comparison and Uncertainty Assessment}
\label{subsec:uncertainties}

\subsubsection{Comparison of Velocity-field Models}

Adding free parameters to a model generally improves its fit to the observations. To assess whether the improvement obtained by allowing depth-dependent stretching justifies the additional parameter, we use the Bayesian information criterion (BIC; \citealt{1978AnSta...6..461S}),
\begin{equation}
\mathrm{BIC}
=
k\ln N-2\ln\widehat{\mathcal{L}},
\label{eq:bic}
\end{equation}
where $k$ is the number of free parameters, $N$ is the number of Cepheids, and $\widehat{\mathcal{L}}$ is the maximized likelihood. The first term penalizes model complexity, whereas the second rewards goodness of fit. A lower BIC is preferred. Including the intrinsic velocity dispersion, the affine models without and with $h$ have nine and ten free parameters, respectively.

The affine model assumes that the sky-plane velocity gradients are spatially constant. If stretching is stronger in one region of the sky than in another, and near-side Cepheids are preferentially distributed in the former region, a regional variation in stretching could be interpreted as a depth dependence. To test for this possibility, we introduce a quadratic velocity field in which each transverse velocity component $v_j$ contains an additional term of the form
\begin{equation*}
q_j(X,Y)=c_{j,1}X^2+c_{j,2}XY+c_{j,3}Y^2,
\qquad j\in\{X,Y\},
\end{equation*}
where the six coefficients $c_{j,m}$ are free parameters with units of km~s$^{-1}$~kpc$^{-2}$. These terms allow the local stretching rate to vary across the sky plane. For example, a velocity field $v_X=a_X+bX+cX^2$ has a local stretching rate of $b+2cX$, whereas the corresponding affine field has a constant stretching rate of $b$. The quadratic model is therefore designed to account for nonlinear variations across the sky plane rather than to describe a general second-order velocity field in three dimensions.

We fit the quadratic field both without and with the depth interaction term $hZr_{\parallel}\boldsymbol{u}_{\mathrm{LMC}}$, giving 15 and 16 free parameters, respectively, including the intrinsic velocity dispersion. We thus compare four models: affine and quadratic fields, each without and with depth-dependent stretching. Comparing the BIC values within each model family allows us to assess whether the depth interaction is favored after accounting for the assumed sky-plane velocity structure.

\subsubsection{Comparison of Near- and Far-side Samples}
\label{subsubsec:near_far_matching}

As a complementary approach to measuring depth-dependent stretching, we divide the Cepheids into near- and far-side samples at the median PW distance and fit an independent affine velocity field to each sample. This allows us to compare their stretching rates without assuming that the rate varies linearly with depth.

The two samples may have different spatial distributions across the sky, which could affect their fitted stretching rates if the velocity field varies between regions. To reduce this effect, we divide the gnomonic tangent plane centered on the SMC Cepheid distribution into $0.6^\circ$ cells and retain cells containing at least two stars from each sample. Within each retained cell, we randomly select stars without replacement from each sample, drawing a number equal to the smaller of the two sample counts in that cell. We use a fixed random seed to ensure reproducibility. This procedure matches the angular distributions at the adopted cell scale, although the physical-position and stellar-population distributions need not be identical.

Using the independently fitted velocity fields, we compare the stretching rates along the projected LMC direction through
\begin{equation}
\Delta S
=
S_{\mathrm{near}}-S_{\mathrm{far}},
\label{eq:near_far_difference}
\end{equation}
where $S_{\mathrm{near}}$ and $S_{\mathrm{far}}$ are the stretching rates of the near- and far-side samples, respectively. A positive $\Delta S$ indicates a higher stretching rate in the near-side sample.

\subsubsection{Uncertainty Assessment and Robustness Tests}

Neighboring Cepheids may share local stellar motions and spatially correlated observational errors. Resampling individual stars independently could therefore underestimate the uncertainties in the fitted velocity gradients. We instead estimate approximate uncertainties using a spatial-block bootstrap, in which groups of neighboring stars are resampled with replacement. For the full sample, we divide the sky into 24 spatial groups using $k$-means clustering. For the near--far comparison, we resample the common $0.6^\circ$ cells jointly for the two samples to preserve their angular matching. The bootstrap estimates are obtained using a linearized approximation to the maximum-likelihood fits (Appendix~\ref{app:spatial_bootstrap}).

As a supplementary check, we extend the velocity field to include the internal line-of-sight component and jointly fit the proper motions and available radial velocities without requiring a radial velocity for every star (Appendix~\ref{app:joint_rv}).

We also perform spatial cross-validation to assess whether the improvement obtained by adding depth dependence extends beyond the regions used to fit the model. For each of 20 spatial partitions, we divide the sample into five spatial subsets, fit the velocity field to four subsets, and evaluate the likelihood of the remaining subset. This procedure is repeated until every subset has been withheld once. We compare the summed held-out log likelihoods of the models without and with depth dependence within each partition.

To assess the influence of distance estimates, spatial coverage, and assumptions about the velocity field, we repeat the fits using an alternative PW distance indicator and omit individual well-populated VMC tiles (Appendix~\ref{app:model_sensitivity}).

Spatially correlated astrometric errors and photometric zero-point offsets may introduce coherent changes in the inferred velocity field. To examine whether these effects can produce an apparent depth dependence, we generate simulated catalogs from the fitted velocity fields with $h=0$, incorporating spatially correlated Gaia proper-motion errors \citep{2021MNRAS.505.5978V} and VMC tile zero-point offsets in addition to random errors. We then refit the simulated catalogs and compare the resulting values of $h$ with those obtained from the observations (Appendix~\ref{app:correlated_errors}).

Finally, to examine the shape of the depth dependence, we replace the factor $hZ$ in the depth interaction with either a step at $Z_c=0$ or a hyperbolic-tangent transition centered at $Z_c=0$~kpc or $Z_c=-2$~kpc, with a width parameter of 3~kpc. Each candidate has one fitted amplitude, with its transition location and width held fixed. We compare these profiles with the linear profile within each sky-plane velocity-field family using 20 three-fold spatial cross-validation partitions. The profile equations and numerical integration are described in Appendix~\ref{app:depth_profiles}.

Because the likelihood used to calculate the BIC neglects spatial correlations between stars, the BIC difference alone may overstate the statistical support for depth-dependent stretching. We therefore use spatial-block bootstrapping, spatial cross-validation, and simulations incorporating correlated observational errors to assess the robustness of the inferred depth dependence.

\begin{figure*}[!t]
\centering
\includegraphics[width=0.83\textwidth]{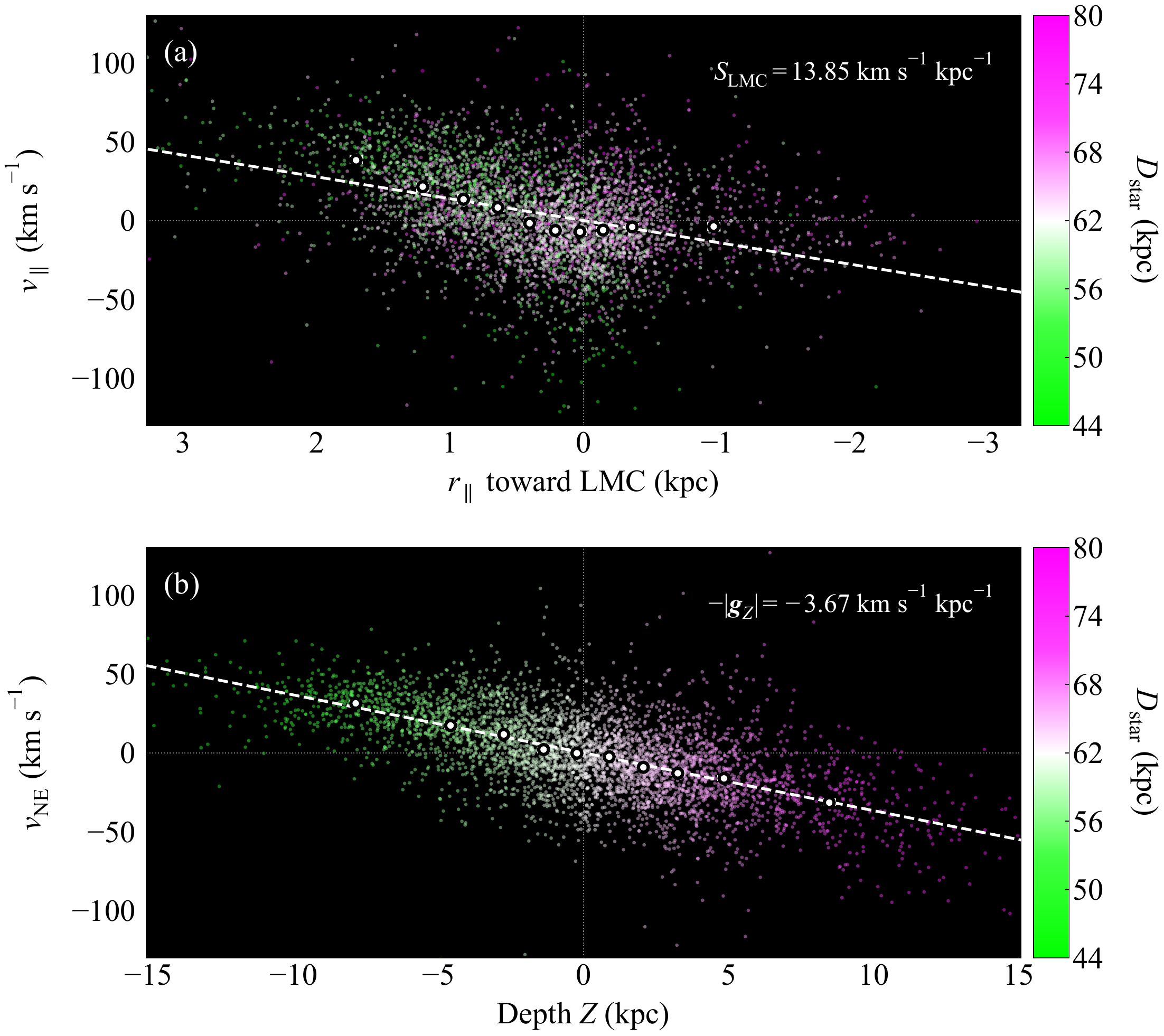}
\caption{Transverse velocity gradients in the affine model. (a) Velocity along the projected LMC direction versus physical position along that direction, after subtracting fitted constant, depth, and perpendicular-gradient terms. (b) Velocity projected opposite to $\boldsymbol g_Z$ (toward the northeast) versus depth, after subtracting the fitted constant and sky-plane terms. Colors show PW distance. White circles mark medians in ten approximately equal-population bins, with 16th--84th percentile intervals from resampling individual stars within each bin; these are not spatial-block confidence intervals. Dashed lines show the gradients from the global affine fit, $S_{\mathrm{LMC}}$ and $-|\boldsymbol g_Z|$, respectively. The residualized velocities illustrate the fitted field rather than providing independent gradient estimates. The displayed axis limits omit some stars from view but not from the analysis.}
\label{fig:two_streaming}
\end{figure*}

\section{Results}
\label{sec:results}
\subsection{Anisotropic Sky-plane Stretching and Near--Far Streaming}
\label{subsec:global_kinematics}

We first fit the affine model (Section~\ref{subsec:affine}), which measures sky-plane stretching and near--far streaming separately. The principal stretching rates of the 4149 Cepheids are
\begin{equation}
(\lambda_1,\lambda_2)=(14.24,5.04)\ \mathrm{km\,s^{-1}\,kpc^{-1}}.
\label{eq:observed_eigenvalues}
\end{equation}
Both rates are positive, indicating expansion along both principal axes in the fitted mean field. The major-axis rate is about 2.8 times the minor-axis rate (a difference of approximately $9.2\ \mathrm{km\,s^{-1}\,kpc^{-1}}$).

The major stretching axis has position angle $127.0^\circ$, close to the LMC direction ($115.1^\circ$). Linearized spatial-block resampling gives approximate 95\% intervals of $[10.52,17.95]\ \mathrm{km\,s^{-1}\,kpc^{-1}}$ and $[3.22,6.48]\ \mathrm{km\,s^{-1}\,kpc^{-1}}$ for the two rates, and $[112.5^\circ,137.5^\circ]$ for the major-axis orientation.
The stretching rate along the projected LMC direction is $S_{\mathrm{LMC}}=13.85\ \mathrm{km\,s^{-1}\,kpc^{-1}}$: at fixed depth and perpendicular position, two locations separated by 1~kpc along this direction have a predicted separation velocity of 13.85~km~s$^{-1}$. Figure~\ref{fig:two_streaming}(a) illustrates this fitted gradient.

In addition to the sky-plane stretching, the affine model reveals a systematic variation of transverse velocity with line-of-sight depth. The fitted gradient is
\begin{equation}
\boldsymbol{g}_Z
=
\frac{\partial\boldsymbol{v}_{\perp}}{\partial Z}
=
\begin{pmatrix}
-2.05\\
-3.04
\end{pmatrix}
\mathrm{km\,s^{-1}\,kpc^{-1}},
\label{eq:observed_depth_streaming}
\end{equation}
with a magnitude of $3.67\ \mathrm{km\,s^{-1}\,kpc^{-1}}$ and a position angle of $214.1^\circ$. Since $Z$ increases away from the observer, this gradient corresponds to southwestward transverse motion of the far-side Cepheids relative to the near-side population, or equivalently northeastward motion of the near-side population relative to the far side.

The position angle of $\boldsymbol g_Z$ differs from that of the major stretching axis (taking its southeastward orientation) by $87.1^\circ$ and from the projected LMC direction by $99.0^\circ$. The best-fitting transverse velocity field thus exhibits nearly orthogonal directions of dominant sky-plane stretching and near--far streaming. These measurements quantify the two directional expansion patterns reported by \citet{2025ApJ...985L...5N} within a common velocity-field framework.

Figure~\ref{fig:two_streaming}(b) illustrates the depth trend projected along the northeastward direction opposite to $\boldsymbol g_Z$, with a fitted slope of $-|\boldsymbol g_Z|$. In both panels, the contributions of the other fitted velocity terms are subtracted to isolate the velocity gradient of interest.

\begin{figure*}[!t]
\centering
\includegraphics[width=0.83\textwidth]{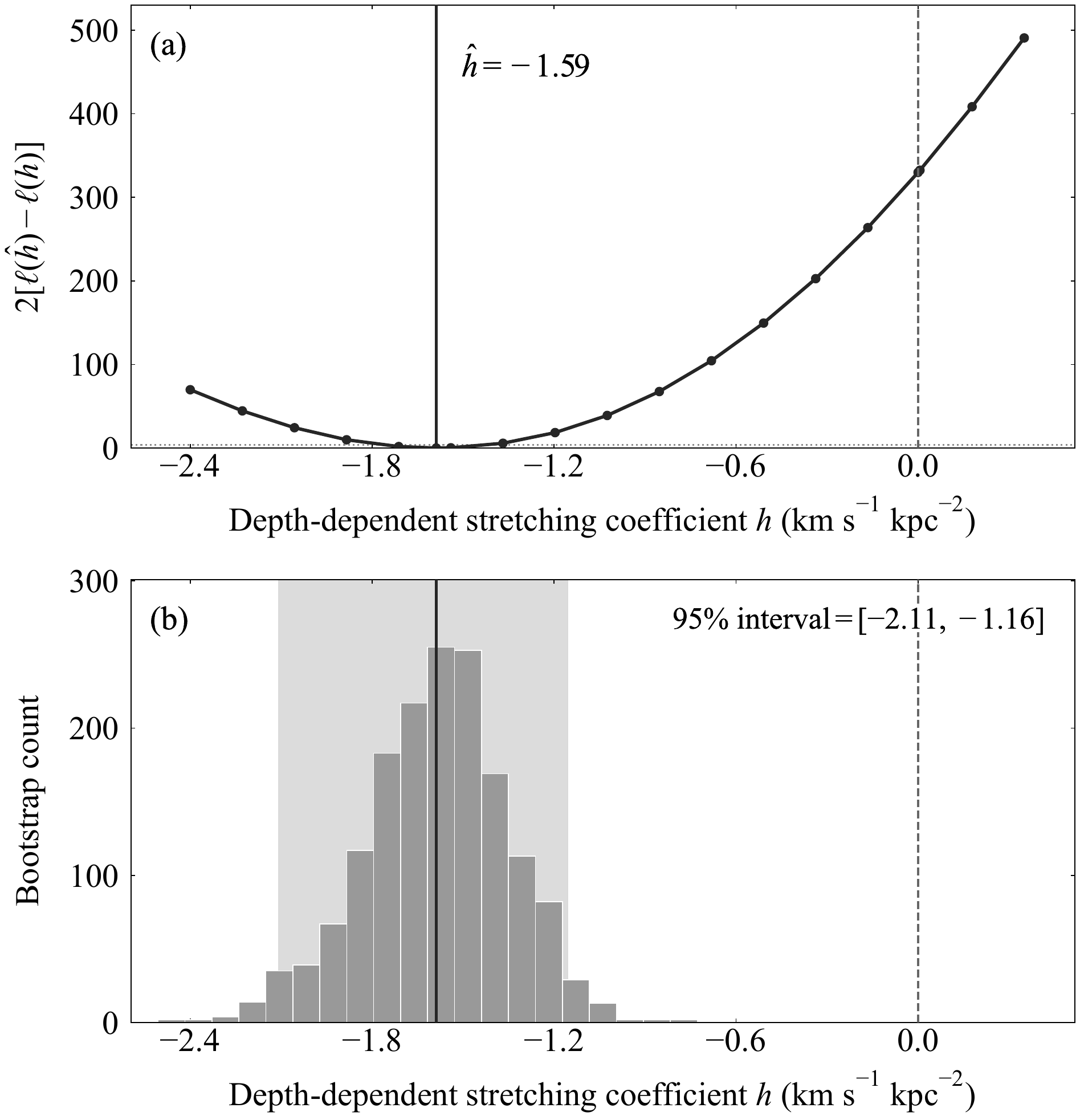}
\caption{Uncertainty in the affine-family depth coefficient $h$. (a) Profile deviance $2[\ell(\hat h)-\ell(h)]$, showing the loss of fit relative to the best-fitting coefficient; the dotted line marks the nominal asymptotic one-parameter 95\% threshold (3.84), without accounting for spatially correlated errors. (b) Distribution of 1600 linearized spatial-block bootstrap estimates, with the central 95\% interval shaded. Solid and dashed vertical lines in both panels mark the full-sample maximum-likelihood estimate $\hat h$ and zero, respectively.}
\label{fig:depth_coefficient}
\end{figure*}

\subsection{Depth Dependence of Stretching along the Projected LMC Direction}
\label{subsec:depth_results}

Allowing the stretching rate along the projected LMC direction to vary with depth (Equation~\ref{eq:depth_model}) yields
\begin{equation}
h=-1.589\ 
\mathrm{km\,s^{-1}\,kpc^{-2}}.
\label{eq:observed_h}
\end{equation}
The negative sign indicates stronger stretching on the near side: in this model two layers separated by 5~kpc differ in stretching rate by about 7.9~km~s$^{-1}$~kpc$^{-1}$. This is a difference in velocity gradient, not in the mean velocities of the two layers.

The maximized log likelihood increases from $8621.64$ to $8786.49$; the BIC decreases from $-17168.30$ to $-17489.67$:
\begin{equation}
\Delta\mathrm{BIC}
=
\mathrm{BIC}_{\mathrm{depth}}
-
\mathrm{BIC}_{\mathrm{affine}}
=
-321.37.
\label{eq:observed_delta_bic}
\end{equation}
The gain in likelihood outweighs the penalty for one additional parameter. We test the sensitivity of this result to nonlinear sky-plane motions in Section~\ref{subsec:robustness}.

Spatial-block linearized resampling gives the approximate 95\% interval
\begin{equation}
h\in[-2.11,-1.16]\ \mathrm{km\,s^{-1}\,kpc^{-2}}.
\label{eq:observed_h_interval}
\end{equation}
The interval lies entirely below zero, supporting stronger stretching on the near side. Figure~\ref{fig:depth_coefficient} shows the profile likelihood and bootstrap distribution. At $Z=0$, the depth-dependent model yields maximum and minimum stretching rates of $(\lambda_1,\lambda_2)=(13.49,5.41)\ \mathrm{km\,s^{-1}\,kpc^{-1}}$, with a major stretching axis at a position angle of $118.1^\circ$.

\begin{figure*}[!t]
\centering
\includegraphics[width=0.83\textwidth]{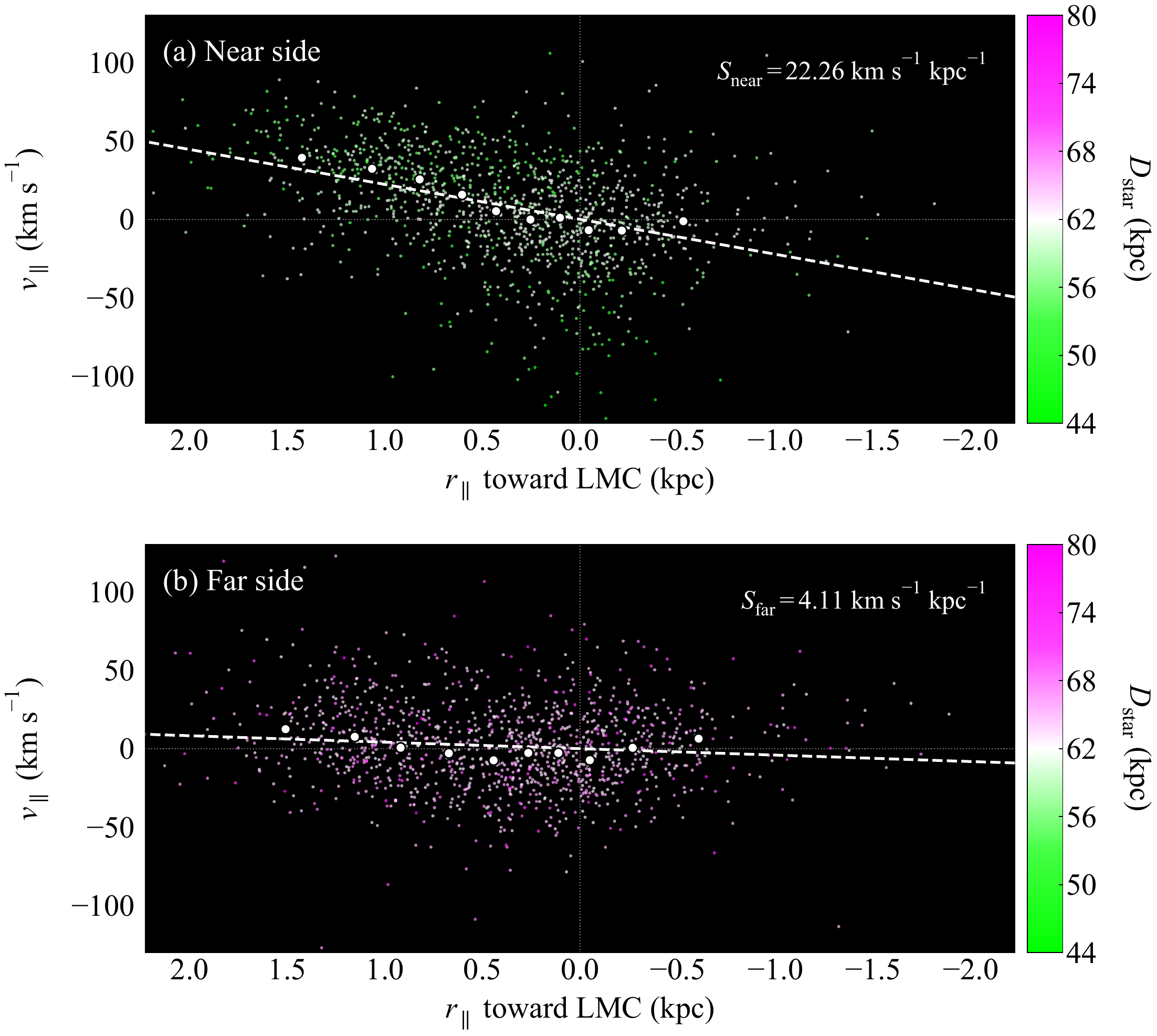}
\caption{Stretching along the projected LMC direction in spatially matched near-side (a) and far-side (b) Cepheids ($N=1230$ each). The groups are defined relative to the median heliocentric distance before angular spatial matching, not by the sign of $Z$. Velocities are corrected for separately fitted constant, depth, and perpendicular-gradient terms. Colors indicate PW distance; white circles are medians in ten approximately equal-population bins, and dashed lines show the gradients of the separately fitted affine fields. Both panels have identical axis limits; stars outside the displayed ranges remain in the fits.}
\label{fig:near_far}
\end{figure*}

To assess the near--far asymmetry without imposing a common linear depth gradient, we independently fit the spatially matched near-side and far-side samples described in Section~\ref{subsubsec:near_far_matching}. The matching procedure yields 1230 Cepheids in each group, distributed across 38 common sky cells. The mean heliocentric distances of the matched samples are 58.87~kpc and 65.58~kpc, respectively.

The independently fitted stretching rates along the projected LMC direction are
\begin{equation}
(S_{\mathrm{near}},S_{\mathrm{far}})=(22.26,4.11)\ \mathrm{km\,s^{-1}\,kpc^{-1}}.
\end{equation}
Their difference is
\begin{equation}
\Delta S
=
S_{\mathrm{near}}-S_{\mathrm{far}}
=
18.15\ \mathrm{km\,s^{-1}\,kpc^{-1}}.
\label{eq:observed_near_far}
\end{equation}
An approximate 95\% interval from spatial-cell bootstrap linearization is $[12.64,23.06]\ \mathrm{km\,s^{-1}\,kpc^{-1}}$.

The near-side rate is approximately 5.4 times the far-side rate. Figure~\ref{fig:near_far} illustrates the fitted gradients after removing the other velocity terms. The positive bootstrap interval for $\Delta S$ confirms that the near--far contrast is also recovered by fitting separate affine fields, without imposing a common linear depth profile. The stretching-rate difference from the separate fits is not constrained to equal the magnitude of the linear depth coefficient multiplied by the difference in mean depth, because the two approaches sample and parameterize the velocity field differently.

\begin{figure*}[!t]
\centering
\includegraphics[width=0.91\textwidth]{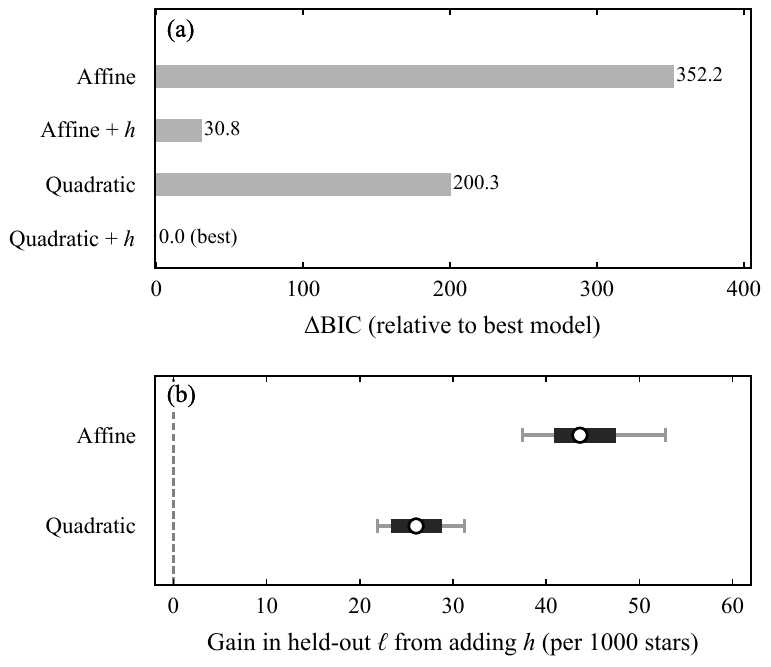}
\caption{Comparison of models for the transverse velocity field. (a) $\Delta\mathrm{BIC}$ relative to the best of the four models with or without the linear depth term $h$; smaller values indicate a preferred model. (b) Held-out log-likelihood gain per 1000 stars from adding $h$ within each sky-plane model family over 20 five-fold spatial partitions; positive values indicate improved prediction in withheld regions. White circles, thick bars, and thin bars show the median, 25th--75th percentiles, and 10th--90th percentiles across partitions, respectively, rather than confidence intervals.}
\label{fig:model_cv}
\end{figure*}

\subsection{Model Dependence and Robustness}
\label{subsec:robustness}

To test whether nonlinear sky-plane motions account for the signal, we compare the four models in Table~\ref{tab:model_comparison}. Without depth dependence, quadratic terms lower the BIC by 151.88 relative to the affine model. Adding the depth term to the quadratic field further reduces BIC by 200.28 and gives $h=-1.497\ \mathrm{km\,s^{-1}\,kpc^{-2}}$, close to the affine estimate. The approximate 95\% spatial-block bootstrap interval for the quadratic estimate is $[-2.01,-1.07]\ \mathrm{km\,s^{-1}\,kpc^{-2}}$, showing that the negative depth coefficient persists when nonlinear sky-plane gradients are included (Appendix~\ref{app:spatial_bootstrap}). The depth-dependent quadratic model has the lowest BIC among these four models, demonstrating the importance of both nonlinear sky-plane structure and depth-dependent stretching (Figure~\ref{fig:model_cv}(a)).

\begin{deluxetable}{lrrr}
\tablecaption{Comparison of Models for the Transverse Velocity Field\label{tab:model_comparison}}
\tablehead{\colhead{Model} & \colhead{$h$} & \colhead{BIC} & \colhead{$\Delta\mathrm{BIC}_{\mathrm{aff}}$}}
\startdata
Affine & \nodata & $-17168.30$ & $0.00$ \\
Affine + depth dependence & $-1.589$ & $-17489.67$ & $-321.37$ \\
Sky-plane quadratic & \nodata & $-17320.17$ & $-151.88$ \\
Sky-plane quadratic + depth dependence & $-1.497$ & $-17520.45$ & $-352.16$ \\
\enddata
\tablecomments{$h$ is in $\mathrm{km\,s^{-1}\,kpc^{-2}}$ and $\Delta\mathrm{BIC}_{\mathrm{aff}}$ is relative to the affine model. Lower BIC is preferred under the same likelihood for all 4149 stars.}
\end{deluxetable}

Across 20 repeated five-fold spatial partitions, adding $h$ improves summed held-out log likelihood in all 20 partitions for both the affine and quadratic fields (median gains of 43.62 and 26.04 per 1000 stars, respectively; Figure~\ref{fig:model_cv}(b)). Thus, the predictive contribution of depth dependence persists when nonlinear sky-plane gradients are allowed. The partitions reuse the same observations and are not independent experiments.

Using $W(J,K_{\mathrm{s}})$ distances for the same stars changes the affine estimate of $h$ from $-1.589\ \mathrm{km\,s^{-1}\,kpc^{-2}}$ to $-1.657\ \mathrm{km\,s^{-1}\,kpc^{-2}}$, supporting depth dependence with an alternative distance indicator (Appendix~\ref{app:model_sensitivity}).

Omitting each of the 11 well-populated VMC tiles in turn retains negative $h$ in both velocity-field families. The largest tile, SMC\_4\_3, contains 1353 Cepheids. Removing it reduces the affine and quadratic magnitudes of $h$ to 1.059~km~s$^{-1}$~kpc$^{-2}$ and 0.913~km~s$^{-1}$~kpc$^{-2}$, respectively; nevertheless, the quadratic $\Delta\mathrm{BIC}$ for adding the depth term remains strongly negative ($-66.14$). BIC favors depth dependence for all 11 quadratic tile exclusions. The magnitude of the inferred gradient depends on spatial coverage, but the preference for depth dependence persists.

For both the affine and quadratic fields, none of the 100 conditional null realizations with correlated Gaia errors and VMC tile zero-point scatter of 0.02~mag, or the 40 realizations with 0.05~mag scatter, reaches the corresponding observed magnitude of $h$ (Appendix~\ref{app:correlated_errors}). In the quadratic case, none reaches the observed BIC improvement either. The adopted angular covariance is a literature-based stress-test prescription rather than an empirical DR4 covariance model. These simulations do not reproduce the measured depth dependence under the tested assumptions.

For the same 3912 Cepheids in the final Gaia DR3 and DR4 samples, the BIC reduction from adding the depth-dependent term to the quadratic velocity field increases from 19.34 to 140.22. The stronger support for depth dependence in DR4 is therefore not attributable solely to changes in sample composition (Appendix~\ref{app:dr3_dr4_comparison}).

The influence of internal line-of-sight motions is assessed by jointly modeling the proper motions of all 4149 Cepheids and the available radial velocities of 461 Cepheids. The resulting quadratic-model estimate, $h=-1.523\ \mathrm{km\,s^{-1}\,kpc^{-2}}$, differs in magnitude by only 1.7\% from the primary proper-motion-only estimate of $-1.497\ \mathrm{km\,s^{-1}\,kpc^{-2}}$. The joint fit thus recovers a similar transverse depth coefficient while allowing for internal line-of-sight motions and a general intrinsic velocity covariance (Appendix~\ref{app:joint_rv}).

\begin{figure*}[!t]
\centering
\includegraphics[width=0.88\textwidth]{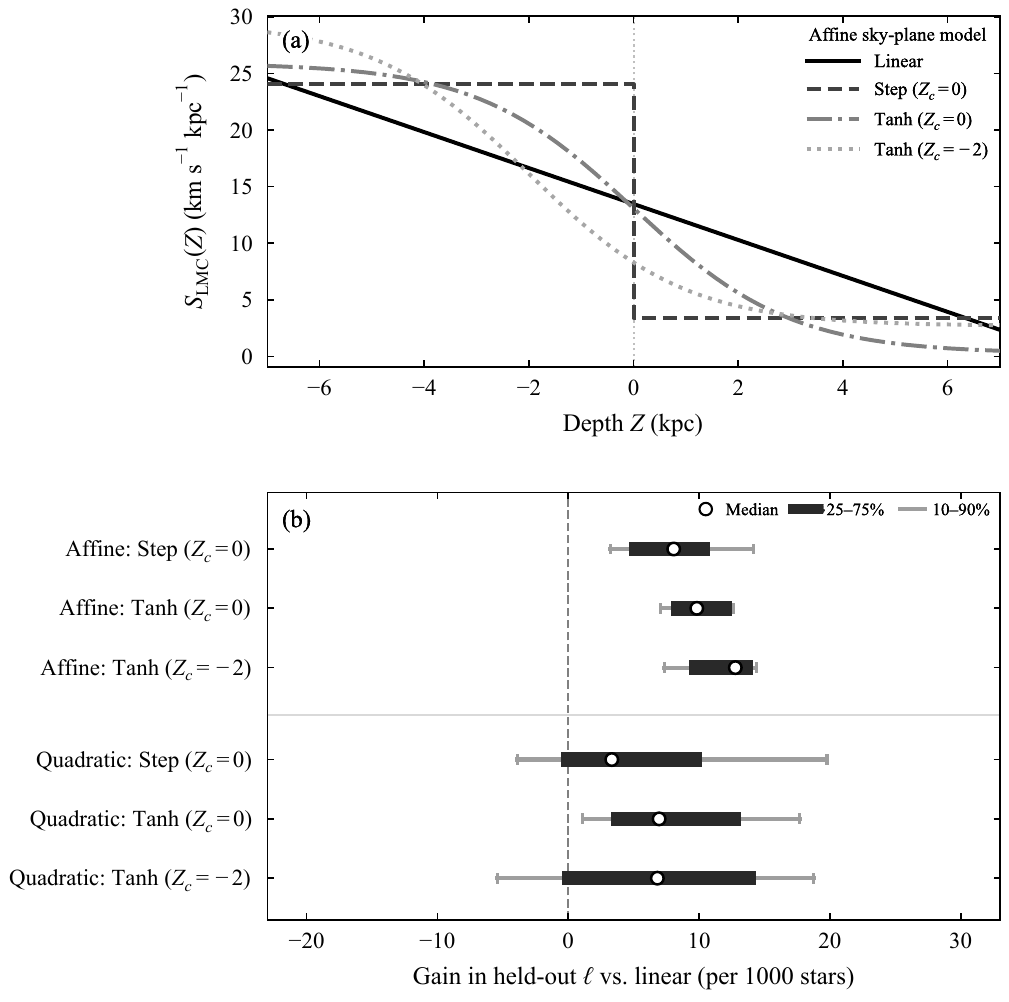}
\caption{Alternative depth profiles for stretching along the projected LMC direction. (a) $S_{\mathrm{LMC}}(Z)$ from full-sample fits of the linear, step, and smooth-transition (tanh) profiles in the affine sky-plane model family only. The fixed transition depths $Z_c$ are in kpc; all tanh profiles have a fixed width parameter $w=3$~kpc. (b) Held-out log-likelihood gain per 1000 stars relative to the linear depth profile within the corresponding sky-plane model family, over 20 three-fold spatial partitions. White circles, thick bars, and thin bars show the median, 25th--75th percentiles, and 10th--90th percentiles across partitions, respectively, rather than confidence intervals.}
\label{fig:depth_profiles}
\end{figure*}

Given the period--age relation of classical Cepheids (e.g., \citealt{2017MNRAS.472..808R}), differences in the period distributions between the near- and far-side populations could reflect differences in their age distributions and associated kinematics. The depth dependence persists when fundamental-mode and first-overtone Cepheids are fitted separately and the velocity-field coefficients other than $h$ and the logarithm of the intrinsic velocity dispersion are allowed to vary linearly with logarithmic period. Matching both angular and period distributions within each pulsation mode yields near--far stretching-rate differences of 17.90~km~s$^{-1}$~kpc$^{-1}$ and 22.62~km~s$^{-1}$~kpc$^{-1}$ for the fundamental-mode and first-overtone samples, respectively (Appendix~\ref{app:period_dependence}). These results indicate that the observed depth dependence cannot be explained solely by differences in pulsation-mode and period distributions.

\subsection{Alternative Depth Profiles}
\label{subsec:depth_profile_results}

To characterize how the stretching rate changes with depth beyond its average gradient, we compare the linear profile with the step and smooth-transition profiles described in Section~\ref{subsec:uncertainties} and Appendix~\ref{app:depth_profiles}. Replacing the linear profile with a step at $Z_c=0$ lowers BIC by 49.82 and 34.80 in the affine and quadratic fields, respectively. All six alternative profiles yield lower BIC values than their corresponding linear profiles, with the largest reductions of 92.97 and 76.80 in the affine and quadratic fields, respectively (Table~\ref{tab:app_depth_cv}). These comparisons are conditional on the specified transition locations and width.

Figure~\ref{fig:depth_profiles}(a) shows the fitted affine-model stretching profiles. In the affine field, the step and smooth profiles centered at $Z_c=0$ and $-2$~kpc yield median held-out log-likelihood gains of 8.06, 9.83, and 12.77 per 1000 stars, respectively, over the corresponding linear profile, with positive gains in all 20 three-fold spatial partitions. In the quadratic field, the corresponding gains are 3.33, 6.95, and 6.81, with positive gains in 15, 19, and 15 partitions, respectively (Figure~\ref{fig:depth_profiles}(b); Table~\ref{tab:app_depth_cv}). Smooth transitions have the largest median gains among the tested candidates in both sky-plane model families. The results favor a nonuniform change in the stretching rate with depth but do not uniquely distinguish a smooth transition from an abrupt one. The linear coefficient $h$ remains a common effective measure of depth dependence.

\section{Discussion}
\label{sec:discussion}

\subsection{Dual-directional Stellar Expansion}
\label{subsec:dual_expansion}

Our velocity-field analysis quantifies the two directional expansion patterns reported by \citet{2025ApJ...985L...5N}. The major sky-plane stretching axis has a position angle of $127.0^\circ$, close to both the projected LMC direction ($115.1^\circ$) and the Cepheid radial-velocity gradient reported in that study ($121.8^\circ$). In contrast, the transverse velocity gradient with depth, $\boldsymbol g_Z$, has a position angle of $214.1^\circ$. The angular difference of $87.1^\circ$ between the southeastward major stretching axis and $\boldsymbol g_Z$ reveals the nearly orthogonal geometry of the two motion patterns in the best-fitting transverse velocity field.

The near--far transverse motion is consistent with the northeastward motion of nearer Cepheids relative to more distant ones reported by \citet{2021MNRAS.502.2859N}. The direction of $\boldsymbol g_Z$ differs by $35.4^\circ$ from the direction of increasing Cepheid distance reported by \citet{2025ApJ...985L...5N}.

The orientation of the major stretching axis suggests a connection to the tidal interaction with the LMC. In a local linear approximation to a spherical LMC potential, the transverse component of the tidal acceleration gradient with respect to depth is parallel or antiparallel to the projected LMC direction, if nonzero. The observed $\boldsymbol g_Z$ is nearly perpendicular to the projected LMC direction, unlike the instantaneous transverse tidal acceleration gradient in this approximation. This geometric difference motivates consideration of the cumulative dynamical response and initial stellar kinematics rather than the present tidal field alone. In their interpretation of the northeast--southwest distance gradient, \citet{2025ApJ...985L...5N} considered earlier encounters with the LMC or interactions with the Milky Way. The changing orientation of the tidal field during an encounter could also contribute to differently oriented velocity gradients within a single interaction history.

\subsection{Depth-dependent Stretching and Dynamical Evolution}
\label{subsec:tidal_interpretation}

The anisotropic expansion of the SMC has also been quantified using a linear velocity-gradient model based on VMC proper motions and an adopted common distance \citep{2026A&A...710L..20V}. Complementing this work and the Gaia DR4 study of the Magellanic Clouds \citep{2026arXiv261204025G}, our analysis explicitly quantifies how the strength of transverse stretching varies with depth. In addition to the systematic northeast--southwest motion between depths, the stretching along the projected LMC direction is approximately 5.4 times stronger on the near side than on the far side. The two directional motion patterns therefore cannot be adequately represented by a superposition of depth-dependent mean transverse motion and depth-independent sky-plane stretching.

The stronger near-side stretching suggests a spatially varying dynamical response to the LMC, which lies closer to the observer than the SMC. The measured stretching is along the projected LMC direction; it does not establish stretching along the actual three-dimensional SMC--LMC separation vector. Given the substantial line-of-sight extent of the SMC, stars at different depths may have experienced considerably different tidal perturbations during past encounters. The measured velocity gradients retain the effects of both the initial stellar kinematics and the changing gravitational field during the interaction; the present near--far contrast need not directly follow the current tidal-force amplitude. The observed depth dependence thus characterizes the spatially nonuniform dynamical evolution of the Cepheid population.

The persistence of the near--far stretching contrast after matching the period distributions within each pulsation mode suggests that spatial differences in stellar age distributions alone are unlikely to account for the observed depth dependence. The contrast may therefore reflect spatially varying dynamical evolution even among Cepheids with similar pulsation periods and hence broadly comparable ages.

The inverse stretching rates of the spatially matched near- and far-side samples correspond to characteristic deformation timescales of approximately 44~Myr and 238~Myr, respectively. These timescales describe the inverse fractional separation rates implied by the present velocity field rather than the elapsed time since an encounter. Their substantial difference indicates that the stretching along the projected LMC direction cannot be characterized by a single common deformation timescale. Both timescales are of the same order as the approximately 100~Myr elapsed since the direct LMC--SMC collision in the model examined by \citet{2026ApJ..1000...50R}.

The collision analysis of \citet{2026ApJ..1000...50R} illustrates how gravitational perturbations can generate preferential outward motions in both stars and gas, while hydrodynamic interactions further alter the gas velocity field. Their stellar analysis focuses on the pre-existing stellar disk, intended for comparison with populations older than 1~Gyr. Their gas results are also relevant to younger stellar populations because newly formed stars may inherit the motions of their natal gas. In particular, they estimate a ram-pressure-induced velocity change of approximately 30~km~s$^{-1}$ during the collision. For comparison, the affine-model value of $|\boldsymbol g_Z|$ corresponds to a transverse velocity difference of approximately 18~km~s$^{-1}$ between locations separated by 5~kpc in depth at fixed sky-plane position.

Although the gas velocity change and the stellar velocity difference are distinct quantities, their comparison illustrates that hydrodynamic perturbations can be substantial on the scale of the measured stellar motions. Cepheids formed from disturbed gas may inherit part of this kinematic imprint. Their present velocity field may thus record the interaction both directly through gravitational perturbations to the stars and indirectly through the motions of their natal gas.

\subsection{Implications for the Three-dimensional Stellar Structure}
\label{subsec:stellar_components}

The variation in stretching rate with depth may arise from continuous deformation or from the superposition of stellar structures with different kinematics. Models of the LMC--SMC interaction predict extended tidal structures along the line of sight \citep{2012ApJ...750...36D}, and observations of red-clump and red-giant stars have reported foreground structures in the eastern SMC \citep{2021MNRAS.500.2757O,2021MNRAS.508.5854J,2024MNRAS.529.3858A}. Hydrodynamical simulations by \citet{2026ApJ..1000...50R} further show that a tidal tail generated by an LMC--SMC collision can produce a bimodal gas distribution along the longest stellar axis, used as a proxy for the line of sight, offering a possible explanation for the gas structures inferred by \citet{2024ApJ...962..120M}.

The stronger stretching of the near-side Cepheids indicates a spatially nonuniform dynamical response within the SMC. The pronounced near--far contrast provides an additional observational constraint on interaction models.

The improved predictive performance of the nonlinear depth profiles in Figure~\ref{fig:depth_profiles} indicates that stellar stretching does not necessarily decrease at a constant rate with depth. Among the tested profiles, smooth transitions yield the largest median predictive gain in both sky-plane velocity-field families. This suggests that the depth dependence of stretching is more pronounced over certain depth ranges than others. Such a variation may reflect either continuous stellar deformation or a changing contribution from overlapping stellar structures with different kinematics; the present measurements do not uniquely distinguish these interpretations.

The magnitude of $h$ decreases when the central tile SMC\_4\_3 is omitted, although the preference for depth dependence persists even in the quadratic velocity field. Both the full-sample fits and the spatially matched near--far comparison support the near--far contrast. The coefficient $h$ consequently provides an effective measure of depth dependence over the sampled region.

The nearly orthogonal motion patterns and the pronounced depth dependence of stretching reveal a spatially nonuniform dynamical response within the SMC. Models of the SMC's interaction history must therefore account not only for its substantial line-of-sight extent and global expansion but also for the orientations of the two motion patterns and the variation of stellar stretching with depth. These measurements provide new quantitative constraints on the dynamical evolution of the SMC.

\section{Conclusions}
\label{sec:conclusions}

Using individual period--Wesenheit distances and Gaia DR4 proper motions for 4149 classical Cepheids in the SMC, we quantify the dual-directional expansion reported by \citet{2025ApJ...985L...5N} within a common transverse velocity-field framework. An affine model yields major- and minor-axis stretching rates of 14.24~km~s$^{-1}$~kpc$^{-1}$ and 5.04~km~s$^{-1}$~kpc$^{-1}$, with the major stretching axis at a position angle of $127.0^\circ$, close to the projected LMC direction ($115.1^\circ$). The transverse velocity gradient with depth, $\boldsymbol g_Z$, has a magnitude of 3.67~km~s$^{-1}$~kpc$^{-1}$ and a position angle of $214.1^\circ$, nearly perpendicular to both the dominant stretching axis and the projected LMC direction. The relative transverse motions of near- and far-side Cepheids reveal a second pattern of stellar stretching in projection along the northeast--southwest direction.

Furthermore, the stretching rate along the projected LMC direction depends on line-of-sight depth. The depth-dependent affine model yields $h=-1.59$~km~s$^{-1}$~kpc$^{-2}$, with an approximate 95\% spatial-block bootstrap interval of $[-2.11,-1.16]$~km~s$^{-1}$~kpc$^{-2}$. Separate fits to spatially matched near- and far-side samples yield stretching rates of 22.26~km~s$^{-1}$~kpc$^{-1}$ and 4.11~km~s$^{-1}$~kpc$^{-1}$, respectively, indicating that the near-side stretching rate is approximately 5.4 times that on the far side. The corresponding characteristic deformation timescales are approximately 44~Myr and 238~Myr.

The approximate 95\% spatial-block bootstrap intervals for both the affine and quadratic depth coefficients lie below zero. Spatial cross-validation and individual VMC tile exclusions also support depth dependence in both fields. Conditional null simulations incorporating correlated astrometric errors and photometric zero-point offsets do not reproduce the observed depth gradients in either velocity-field family under the tested assumptions. The depth dependence also persists after accounting for pulsation mode and period-dependent kinematics, suggesting that spatial variations in stellar age distributions alone cannot readily explain the observed stretching contrast. The joint proper-motion and radial-velocity fit recovers a quadratic depth coefficient differing in magnitude by only 1.7\% from the primary transverse-field estimate. Smooth-transition profiles also improve median held-out prediction relative to the linear profile in both fields. The quadratic field with depth dependence has the lowest BIC among the four affine and quadratic models with or without a linear depth term. The comparison of the same 3912 Cepheids in Gaia DR3 and DR4 confirms that the stronger support for depth-dependent stretching in DR4 is not due solely to the changed sample membership (Appendix~\ref{app:dr3_dr4_comparison}).

The nearly orthogonal motion patterns and pronounced near--far contrast in stretching reveal a spatially nonuniform transverse velocity field in the SMC's young stellar population. The orientation of the gradients and their variation with depth offer insight into the interaction history, including the possible roles of earlier tidal perturbations and motions inherited from natal gas. The present conclusions concern the transverse velocity field; the supplementary radial-velocity fit tests the robustness of its depth dependence. A dedicated analysis of the full three-dimensional velocity-gradient tensor, including the selection and pulsation-related uncertainties of radial-velocity measurements, remains a separate avenue for investigation. A complementary direction is to combine the velocity-field analysis with Cepheid ages inferred from period--age--color relations \citep{2017MNRAS.472..808R}. Comparing populations formed at different epochs relative to the proposed collision would provide a means of exploring the role of motions inherited from disturbed natal gas alongside gravitational perturbations to the stars.

\begin{acknowledgments}
This work has made use of data from the European Space Agency (ESA) mission Gaia (\url{https://www.cosmos.esa.int/gaia}), processed by the Gaia Data Processing and Analysis Consortium (DPAC; \url{https://www.cosmos.esa.int/web/gaia/dpac/consortium}). Funding for DPAC has been provided by national institutions, in particular the institutions participating in the Gaia Multilateral Agreement.

This work is based on data products created from observations collected at the European Organisation for Astronomical Research in the Southern Hemisphere under ESO programme 179.B-2003 (the VISTA Magellanic Clouds survey). The author acknowledges the OGLE project for access to its photometric catalogs.
\end{acknowledgments}

\facilities{Gaia, ESO:VISTA, OGLE}

\software{NumPy \citep{2020Natur.585..357H},
SciPy \citep{2020NaMet..17..261V},
pandas \citep{2010scpy.soft.....M},
Matplotlib \citep{2007CSE.....9...90H},
Jupyter \citep{2016ppap.book...87K},
Astropy \citep{2013A&A...558A..33A,2018AJ....156..123A,2022ApJ...935..167A},
astroquery \citep{2019AJ....157...98G},
scikit-learn \citep{2011JMLR...12.2825P}}

\appendix
\setcounter{table}{0}
\renewcommand{\thetable}{A\arabic{table}}
\renewcommand{\theHtable}{A.\arabic{table}}
\renewcommand{\theHequation}{\thesection.\arabic{equation}}

\section{Comparison between Gaia DR3 and DR4}
\label{app:dr3_dr4_comparison}

To assess the scientific impact of Gaia DR4 on studies of internal stellar kinematics at the distance of the Magellanic Clouds, we compare our results with those obtained using Gaia DR3 \citep{2023A&A...674A...1G} under the same velocity-field framework and PW distance prescription.

For the DR3 analysis, we adopt the OGLE--Gaia cross-match of \citet{2025ApJ...985L...5N}, obtained with a $0.5\arcsec$ radius. Of the 4246 PW-selected Cepheids, 4236 have unique matches with usable proper motions. Requiring RUWE below 1.4 \citep{2021A&A...649A...2L} and valid positive-definite proper-motion covariance matrices leaves 3927 Cepheids. The corresponding DR4 sample contains 4149 Cepheids, as described in Section~\ref{sec:data}. We compare both the full selected samples and the 3912 Cepheids common to the two releases, so that the influence of changing sample membership can be assessed separately.

Among the 3912 Cepheids common to the two final samples, the median formal proper-motion uncertainties decrease from $(0.066,0.061)$~mas~yr$^{-1}$ in DR3 to $(0.023,0.021)$~mas~yr$^{-1}$ in DR4 for the eastward and northward components, respectively. At the adopted SMC distance of 62~kpc, these uncertainties correspond to transverse velocity uncertainties of approximately 18--19~km~s$^{-1}$ in DR3 and 6--7~km~s$^{-1}$ in DR4, considering only the proper-motion measurement error. This nearly threefold improvement is especially important at extragalactic distances, where internal stellar velocity differences subtend small angular motions.

Table~\ref{tab:dr3_dr4_comparison} summarizes the principal results. The principal stretching rates and the nearly orthogonal geometry of the two directional motion patterns remain similar between the releases. In contrast, the depth dependence of stretching is more pronounced in DR4, with the near-to-far stretching-rate ratio increasing from approximately 2.9 to 5.4.

\begin{deluxetable*}{lrr}
\tabletypesize{\small}
\tablecaption{Comparison of Gaia DR3 and DR4 Results\label{tab:dr3_dr4_comparison}}
\tablehead{\colhead{Quantity} & \colhead{DR3} & \colhead{DR4}}
\startdata
Number of Cepheids & 3927 & 4149 \\
\cutinhead{Formal proper-motion precision (common sample)}
Median $\sigma_{\mu_{\alpha*}}$ (mas~yr$^{-1}$) & 0.066 & 0.023 \\
Median $\sigma_{\mu_\delta}$ (mas~yr$^{-1}$) & 0.061 & 0.021 \\
\cutinhead{Affine velocity field without depth-dependent stretching}
$\lambda_1$ & 14.19 & 14.24 \\
$\lambda_2$ & 4.87 & 5.04 \\
Major-axis PA (deg) & 129.3 & 127.0 \\
$|\boldsymbol g_Z|$ & 3.79 & 3.67 \\
PA of $\boldsymbol g_Z$ (deg) & 220.1 & 214.1 \\
PA difference from southeastward major stretching axis (deg) & 90.8 & 87.1 \\
\cutinhead{Depth-dependent stretching}
$h$ (affine) & $-1.202$ & $-1.589$ \\
$h$ (quadratic) & $-0.743$ & $-1.497$ \\
Approximate 95\% interval for affine $h$ & $[-1.79,-0.73]$ & $[-2.11,-1.16]$ \\
$S_{\mathrm{near}}$ & 16.49 & 22.26 \\
$S_{\mathrm{far}}$ & 5.71 & 4.11 \\
$S_{\mathrm{near}}/S_{\mathrm{far}}$ & 2.89 & 5.42 \\
\cutinhead{Statistical support for the linear depth term}
$\Delta\mathrm{BIC}$ (affine) & $-81.79$ & $-321.37$ \\
$\Delta\mathrm{BIC}$ (quadratic) & $-19.31$ & $-200.28$ \\
$\Delta\mathrm{BIC}$ (quadratic; SMC\_4\_3 omitted) & $+2.47$ & $-66.14$ \\
Median CV gain (affine) & 13.41 & 43.62 \\
Median CV gain (quadratic) & 1.89 & 26.04 \\
Positive CV gains (affine) & 20/20 & 20/20 \\
Positive CV gains (quadratic) & 16/20 & 20/20 \\
\cutinhead{Velocity-field fits to the same 3912 Cepheids}
$h$ (affine) & $-1.201$ & $-1.386$ \\
$h$ (quadratic) & $-0.740$ & $-1.255$ \\
$\Delta\mathrm{BIC}$ (affine) & $-81.94$ & $-239.53$ \\
$\Delta\mathrm{BIC}$ (quadratic) & $-19.34$ & $-140.22$ \\
\enddata
\tablecomments{Stretching rates and $|\boldsymbol g_Z|$ are in km~s$^{-1}$~kpc$^{-1}$; $h$ is in km~s$^{-1}$~kpc$^{-2}$. Formal proper-motion uncertainties are computed for the 3912 common Cepheids; velocity-field fits use the respective full selected samples except in the final section, which uses the common sample. $\Delta\mathrm{BIC}=\mathrm{BIC}_{h\ne0}-\mathrm{BIC}_{h=0}$ within each model family and release. CV denotes 20 repeated five-fold spatial partitions; gains are held-out log-likelihood differences per 1000 stars. The PA difference uses the southeastward orientation of the major stretching axis.}
\end{deluxetable*}

Whereas the principal stretching rates remain similar between Gaia DR3 and DR4, DR4 provides much stronger support for depth-dependent stretching after nonlinear sky-plane motions are accounted for. In DR3, introducing quadratic sky-plane terms reduces the magnitude of $h$ by approximately 38\%, whereas the corresponding reduction is only 6\% in DR4. The depth-dependent quadratic model is now strongly favored even when the central VMC tile SMC\_4\_3 is excluded, and spatial cross-validation consistently favors depth dependence in both the affine and quadratic fields. Moreover, among the four models compared, DR4 favors the quadratic field with depth dependence rather than the depth-dependent affine field preferred by DR3.

The common-sample fits in Table~\ref{tab:dr3_dr4_comparison} also favor a stronger depth dependence in DR4. In particular, the quadratic-model BIC reduction increases from 19.34 to 140.22 when the same 3912 Cepheids are used. The strengthened support for depth dependence in DR4 is therefore not attributable solely to the increase in sample size. Differences between the full-sample and common-sample DR4 fits also indicate some sensitivity to sample membership. Because the two releases share observations, they are not independent measurements.

These results demonstrate that the scientific reach of Gaia DR4 extends beyond improving the precision of previously measured global velocity gradients. At the distance of the SMC, the improved astrometry provides much stronger support for distinguishing different higher-order structures in the transverse velocity field. In particular, the mixed second spatial derivative $h$ (Equation~\ref{eq:h_definition}) describes how a velocity gradient itself changes with three-dimensional position. Robust measurements of such higher-order variations open a new avenue for investigating the spatially nonuniform dynamical response of nearby galaxies to interactions, extending stellar kinematic studies beyond the conventional characterization of global rotation and expansion.

\setcounter{figure}{0}
\renewcommand{\thefigure}{B\arabic{figure}}
\renewcommand{\theHfigure}{B.\arabic{figure}}
\setcounter{table}{0}
\renewcommand{\thetable}{B\arabic{table}}
\renewcommand{\theHtable}{B.\arabic{table}}

\begin{figure*}[!t]
\centering
\includegraphics[width=0.87\textwidth]{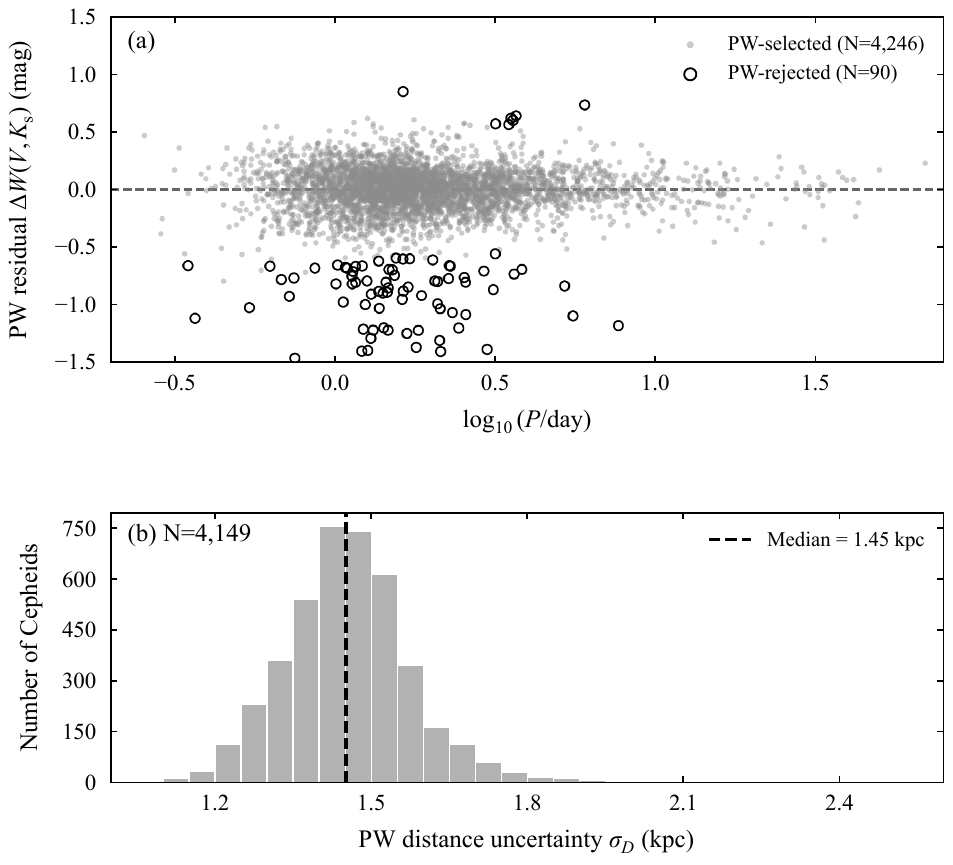}
\caption{PW selection and distance uncertainties. (a) Mode-specific $W(V,K_{\mathrm{s}})$ residuals for 4246 PW-selected stars (gray) and 90 PW-rejected stars (open circles), of which 81 lie within the plotted range. The 167 objects with invalid $V$ photometry are excluded before clipping. (b) Propagated individual PW distance uncertainties for all 4149 Cepheids in the final Gaia DR4 sample, computed under the adopted error prescription; the dashed line marks the median of 1.45~kpc. The displayed distance-uncertainty range includes the entire final sample.}
\label{fig:distance_diagnostics}
\end{figure*}

\section{Likelihood and Error Model}
\label{app:likelihood}

\subsection{Period--Wesenheit Distance Uncertainties}
\label{app:distance_errors}

The distance estimate depends on both the measured magnitudes and the scatter around the adopted PW relation. For $W(V,K_{\mathrm{s}})=1.13K_{\mathrm{s}}-0.13V$, treating the photometric errors as independent and adding the effective PW scatter in quadrature gives the adopted error budget
\begin{equation}
\sigma_{W,i}^{2}
=
(1.13\sigma_{K_{\mathrm{s}},i})^{2}
+
(0.13\sigma_{V,i})^{2}
+
\sigma_{\mathrm{PW}}^{2},
\label{eq:app_pw_uncertainty}
\end{equation}
where $\sigma_{K_{\mathrm{s}},i}$ is the reported mean-magnitude error, $\sigma_{V,i}=0.02$~mag is an adopted representative $V$-band uncertainty rather than an individually measured error, and $\sigma_{\mathrm{PW}}=0.05$~mag is the adopted effective scatter. Both adopted values follow \citet{2017MNRAS.472..808R}. Calibration-coefficient uncertainties are not included; the quoted individual errors therefore do not represent all possible coherent distance-scale uncertainties.

Using the distance relation in Equation~(\ref{eq:pw_distance}), first-order error propagation gives
\begin{equation}
\sigma_{D,i}
=
\frac{\ln 10}{5}D_{\mathrm{star},i}\sigma_{W,i}.
\label{eq:app_distance_uncertainty}
\end{equation}
The median individual distance uncertainty in the primary sample is 1.45~kpc (Figure~\ref{fig:distance_diagnostics}). We do not use the observed dispersion of PW residuals across the SMC as an estimate of individual distance uncertainty, since that dispersion also contains the galaxy's substantial physical depth.

For the likelihood calculation, we approximate the uncertainty distribution of the latent heliocentric distance by a Gaussian in linear distance,
\begin{equation}
p(D\mid D_{\mathrm{star},i})
\simeq
\mathcal N
\left(
D;D_{\mathrm{star},i},\sigma_{D,i}^{2}
\right),
\label{eq:app_distance_distribution}
\end{equation}
Here $D$ is the latent (trial) distance, distinct from the measured PW estimate $D_{\mathrm{star},i}$. This Gaussian approximation neglects the small asymmetry of magnitude-to-distance conversion. No additional prior on the spatial density of Cepheids within the SMC is imposed; coherent photometric errors are assessed separately.

\subsection{Projection into Proper-motion Space}
\label{app:pm_projection}

The transverse velocity field is defined along the fixed eastward and northward unit vectors at the adopted SMC center, $\boldsymbol e_0$ and $\boldsymbol n_0$. For each Cepheid, the local proper-motion basis vectors are denoted by $\boldsymbol e_i$ and $\boldsymbol n_i$, while $\boldsymbol r_0$ denotes the line-of-sight unit vector toward the SMC center.

The three-dimensional systemic velocity is constructed as
\begin{equation}
\boldsymbol V_{\mathrm{sys}}
=
\kappa D_{\mathrm{SMC}}
\left(
\mu_{\alpha*,0}\boldsymbol e_0+
\mu_{\delta,0}\boldsymbol n_0
\right)
+
v_{\mathrm{los},0}\boldsymbol r_0,
\label{eq:app_systemic_velocity}
\end{equation}
where $\kappa=4.74047$ converts proper motions in mas~yr$^{-1}$ at distances in kpc into transverse velocities in km~s$^{-1}$.

The local east and north directions vary across the SMC. To compare the fixed Cartesian velocity field with Gaia proper motions, we define two projection matrices. The first projects a three-dimensional vector onto the local astrometric basis,
\begin{equation}
\mathbf P_i=
\begin{pmatrix}
\boldsymbol e_i^{\mathsf T}\\
\boldsymbol n_i^{\mathsf T}
\end{pmatrix}
\end{equation}
while the second projects the two velocity components defined at the SMC center onto the same basis,
\begin{equation}
\mathbf B_i=
\begin{pmatrix}
\boldsymbol e_i\cdot\boldsymbol e_0 &
\boldsymbol e_i\cdot\boldsymbol n_0\\
\boldsymbol n_i\cdot\boldsymbol e_0 &
\boldsymbol n_i\cdot\boldsymbol n_0
\end{pmatrix}.
\label{eq:app_projection}
\end{equation}
At a trial heliocentric distance $D$, the model proper motion is
\begin{equation}
\boldsymbol\mu_{\mathrm{mod},i}(D)
=
\frac{
\mathbf P_i\boldsymbol V_{\mathrm{sys}}
+
\mathbf B_i
\boldsymbol v_{\perp}(X_i,Y_i,Z_i)
}{
\kappa D
}.
\label{eq:app_predicted_pm}
\end{equation}

In Equation~\ref{eq:app_predicted_pm}, the coordinates $(X_i,Y_i,Z_i)$ are evaluated using Equation~\ref{eq:coordinates} with $D$ in place of $D_{\mathrm{star},i}$; the same trial distance is used in the proper-motion conversion.

The primary models include only the internal velocity components along the fixed $X$ and $Y$ axes; the systemic line-of-sight velocity is still included in $\boldsymbol V_{\mathrm{sys}}$. The influence of the internal velocity component along the $Z$ axis is assessed separately in Appendix~\ref{app:joint_rv}.

\subsection{Distance-marginalized Gaussian-mixture Likelihood}
\label{app:mixture_likelihood}

For each Cepheid, the observational covariance matrix of the two Gaia proper-motion components is
\begin{equation}
\mathbf C_{\mu,i}
=
\begin{pmatrix}
\sigma_{\mu_{\alpha*,i}}^{2} &
\rho_i\sigma_{\mu_{\alpha*,i}}\sigma_{\mu_{\delta,i}}\\
\rho_i\sigma_{\mu_{\alpha*,i}}\sigma_{\mu_{\delta,i}} &
\sigma_{\mu_{\delta,i}}^{2}
\end{pmatrix},
\label{eq:app_pm_covariance}
\end{equation}
where $\rho_i$ is their reported correlation coefficient.

We assume a common isotropic intrinsic transverse velocity dispersion, $\sigma_{\mathrm{int}}$, which is fitted jointly with the velocity-field parameters. At a trial distance $D$, the total covariance of the principal likelihood component is
\begin{equation}
\boldsymbol\Sigma_{0,i}(D)
=
\mathbf C_{\mu,i}
+
\frac{\sigma_{\mathrm{int}}^{2}}{(\kappa D)^2}
\mathbf B_i\mathbf B_i^{\mathsf T}.
\label{eq:app_covariance_main}
\end{equation}

To reduce sensitivity to astrometric outliers, we adopt a two-component Gaussian mixture. The broad component has an additional transverse velocity dispersion of $\sigma_{\mathrm{out}}=120$~km~s$^{-1}$, giving
\begin{equation}
\boldsymbol\Sigma_{1,i}(D)
=
\boldsymbol\Sigma_{0,i}(D)
+
\frac{\sigma_{\mathrm{out}}^{2}}{(\kappa D)^2}
\mathbf B_i\mathbf B_i^{\mathsf T}.
\label{eq:app_covariance_outlier}
\end{equation}
The mixture fraction is fixed at $\epsilon=0.03$, and both components share the same model mean.

The conditional likelihood of the observed proper motion, $\boldsymbol\mu_i$, at distance $D$ is
\begin{align}
p(\boldsymbol\mu_i\mid D,\boldsymbol\theta)
={}&
(1-\epsilon)
\mathcal N_2
\left(
\boldsymbol\mu_i;
\boldsymbol\mu_{\mathrm{mod},i}(D),
\boldsymbol\Sigma_{0,i}(D)
\right)
\nonumber\\
&+
\epsilon
\mathcal N_2
\left(
\boldsymbol\mu_i;
\boldsymbol\mu_{\mathrm{mod},i}(D),
\boldsymbol\Sigma_{1,i}(D)
\right),
\label{eq:app_mixture}
\end{align}
where $\boldsymbol\theta$ represents the fitted parameters.

The likelihood contribution of each star is obtained by marginalizing over its uncertain distance,
\begin{equation}
\mathcal L_i(\boldsymbol\theta)
=
\int
p(\boldsymbol\mu_i\mid D,\boldsymbol\theta)
p(D\mid D_{\mathrm{star},i})\,dD.
\label{eq:app_marginal_likelihood}
\end{equation}

We evaluate this integral using five-point Gauss--Hermite quadrature,
\begin{equation}
\mathcal L_i(\boldsymbol\theta)
\simeq
\sum_{q=1}^{5}
\widetilde w_q\,
p\left(
\boldsymbol\mu_i
\mid D_{iq},\boldsymbol\theta
\right),
\label{eq:app_quadrature}
\end{equation}
where
\begin{equation}
D_{iq}
=
\max\left(
1\ \mathrm{kpc},
D_{\mathrm{star},i}+\sigma_{D,i}x_q
\right).
\end{equation}
Here $x_q$ and $\widetilde w_q$ are the nodes and normalized weights for integration against a standard normal distribution. The lower distance bound is a numerical safeguard and lies far outside the relevant distance range.

The model parameters are estimated by maximizing
\begin{equation}
\ln\mathcal L(\boldsymbol\theta)
=
\sum_{i=1}^{N}
\ln\mathcal L_i(\boldsymbol\theta).
\label{eq:app_total_likelihood}
\end{equation}
The intrinsic velocity dispersion is optimized in logarithmic form to enforce positivity. The same mixture likelihood and distance-marginalization procedure are applied to all principal velocity-field models.

This likelihood includes the reported covariance between the two proper-motion components of each star but assumes conditional independence between different stars. Spatially correlated astrometric errors are treated in separate sensitivity tests rather than directly marginalized in the primary likelihood.

\setcounter{figure}{0}
\renewcommand{\thefigure}{C\arabic{figure}}
\renewcommand{\theHfigure}{C.\arabic{figure}}
\setcounter{table}{0}
\renewcommand{\thetable}{C\arabic{table}}
\renewcommand{\theHtable}{C.\arabic{table}}

\begin{figure*}[!t]
\centering
\includegraphics[width=0.88\textwidth]{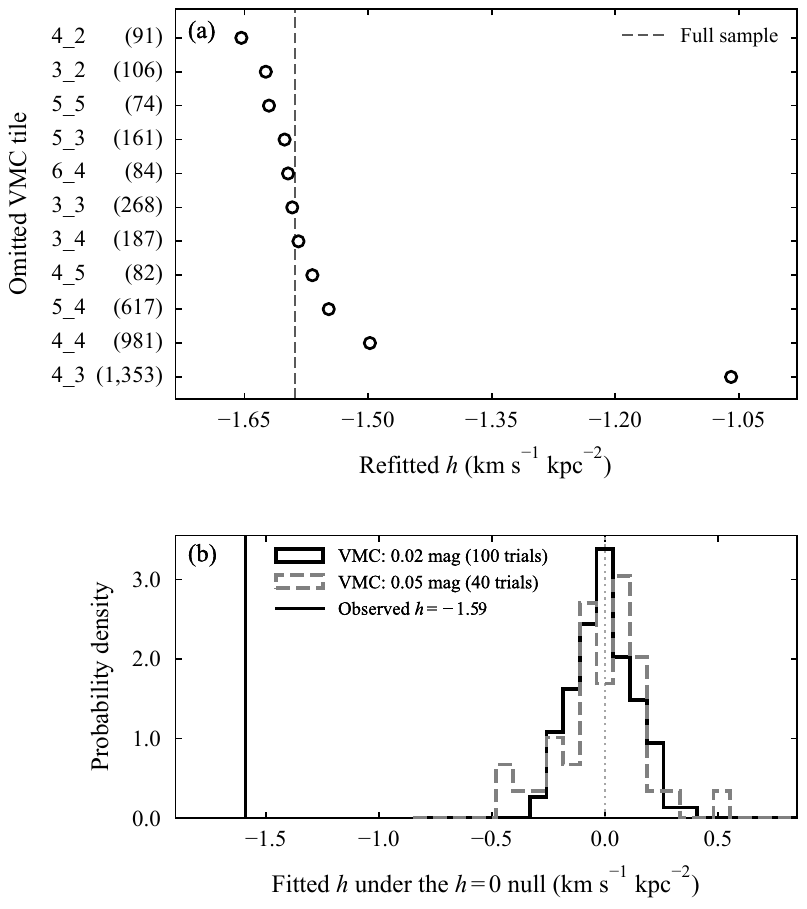}
\caption{Affine-family robustness tests. (a) Refitted depth coefficient $h$ after excluding individual VMC tiles, ordered by the refitted value; parentheses give the number of omitted Cepheids. The dashed line marks the full-sample fit. (b) Normalized distributions of fitted $h$ in conditional simulations under the $h=0$ null, including the adopted literature-based Gaia spatial covariance and independent Gaussian VMC tile zero-point offsets with standard deviations of 0.02~mag (100 realizations) or 0.05~mag (40 realizations). The solid vertical line marks the observed $h$ and the dotted line marks zero. The covariance prescription is a stress test, not an empirically calibrated DR4 error model.}
\label{fig:robustness_null}
\end{figure*}

\section{Supplementary Robustness Tests}
\setcounter{equation}{0}
\label{app:robustness}

\subsection{Spatial Resampling and the Near--Far Comparison}
\label{app:spatial_bootstrap}

Resampling individual stars would treat neighboring measurements as independent and could underestimate uncertainty if they share local kinematics or observational errors. We partition the sample into 24 spatial blocks by $k$-means clustering of the gnomonic coordinates and draw 24 blocks with replacement in each of 1600 replicates. We approximate the parameter fluctuations using fixed-weight generalized least squares (GLS), centered on the full maximum-likelihood estimates rather than replacing them with the GLS estimates.

At the measured PW distance $D_i=D_{\mathrm{star},i}$, write the model proper motion as $\boldsymbol o_i+\mathbf M_i\boldsymbol\beta$, where $\boldsymbol o_i$ is the projected systemic motion, $\mathbf M_i$ is the design matrix for the adopted velocity field, and $\boldsymbol\beta$ contains its velocity coefficients. Let $\widehat{\boldsymbol\beta}$ and $\widehat\sigma_{\mathrm{int}}$ denote the full-likelihood estimates. We approximate the effect of distance uncertainty on the proper-motion covariance to first order, defining
\begin{equation}
\mathbf Q_{k,i}=\boldsymbol\Sigma_{k,i}(D_i)+\sigma_{D,i}^2\boldsymbol d_i\boldsymbol d_i^{\mathsf T},\qquad k=0,1,
\end{equation}
where $\boldsymbol\Sigma_{k,i}$ is evaluated at $\widehat\sigma_{\mathrm{int}}$ and $\boldsymbol d_i=\partial\boldsymbol\mu_{\mathrm{mod},i}/\partial D$ is evaluated at the full-likelihood velocity coefficients by a central finite difference with a distance increment of 0.01~kpc on either side. Using the Gaussian densities $f_{k,i}=\mathcal N_2(\boldsymbol\mu_i;\boldsymbol\mu_{\mathrm{mod},i}(D_i),\mathbf Q_{k,i})$, the fixed GLS weights are
\begin{align}
\gamma_i&=\frac{(1-\epsilon)f_{0,i}}{(1-\epsilon)f_{0,i}+\epsilon f_{1,i}},\\
\mathbf W_i&=\gamma_i\mathbf Q_{0,i}^{-1}+(1-\gamma_i)\mathbf Q_{1,i}^{-1}.
\end{align}
For block $b$, define
\begin{align}
\mathbf U_b&=\sum_{i\in b}\mathbf M_i^{\mathsf T}\mathbf W_i\mathbf M_i,\\
\boldsymbol t_b&=\sum_{i\in b}\mathbf M_i^{\mathsf T}\mathbf W_i(\boldsymbol\mu_i-\boldsymbol o_i).
\end{align}
For bootstrap block multiplicities $m_b$, the GLS solution is
\begin{equation}
\boldsymbol\beta^{*}_{\mathrm{GLS}}=\left(\sum_b m_b\mathbf U_b\right)^{-1}\sum_b m_b\boldsymbol t_b.
\end{equation}
The unresampled GLS solution $\boldsymbol\beta_{\mathrm{GLS}}$ uses $m_b=1$ for every block. For a derived quantity $F$, the bootstrap estimate is $F(\widehat{\boldsymbol\beta})+F(\boldsymbol\beta^{*}_{\mathrm{GLS}})-F(\boldsymbol\beta_{\mathrm{GLS}})$, with angular differences wrapped modulo $180^\circ$ for principal-axis orientations. The central 95\% of the resulting draws gives approximate intervals of $[10.52,17.95]\ \mathrm{km\,s^{-1}\,kpc^{-1}}$ and $[3.22,6.48]\ \mathrm{km\,s^{-1}\,kpc^{-1}}$ for the principal rates of the affine field without depth-dependent stretching, and $[-2.11,-1.16]\ \mathrm{km\,s^{-1}\,kpc^{-2}}$ for $h$ in the depth-dependent affine field. Applying the same fixed-weight GLS procedure with the same 24 blocks and 1600 block-multiplicity draws to the depth-dependent quadratic field gives an approximate 95\% interval for $h$ of $[-2.01,-1.07]\ \mathrm{km\,s^{-1}\,kpc^{-2}}$. Both depth-coefficient intervals lie entirely below zero. These intervals describe the spatially resampled fluctuations under the fixed-weight approximation, not the results of full nonlinear mixture-likelihood refits.

For the matched near--far samples, we use the 38 common $0.6^\circ$ gnomonic cells as blocks. Each side contains 1230 stars. In this calculation, the fixed GLS weights for each side are instead $\mathbf W_i=\boldsymbol\Sigma_{0,i}(D_i)^{-1}$, evaluated at its own full-likelihood intrinsic dispersion, without the additional distance term or mixture weights used above. We draw the same cell multiplicities for both sides in each of 1000 replicates, thereby preserving angular matching, and center the fluctuations of the GLS near--far stretching-rate difference on the difference from the separate full-likelihood fits. This gives $\Delta S=18.15\ \mathrm{km\,s^{-1}\,kpc^{-1}}$, with an approximate 95\% interval of $[12.64,23.06]\ \mathrm{km\,s^{-1}\,kpc^{-1}}$.

\subsection{Sensitivity to Distance Estimates, Spatial Coverage, and Velocity-field Assumptions}
\label{app:model_sensitivity}

To assess sensitivity to the adopted photometric distance indicator, we repeat the affine fit using the $W(J,K_{\mathrm{s}})$ relation and intrinsic PW scatter of 0.04~mag adopted by \citet{2017MNRAS.472..808R}, retaining the same stars. This changes affine $h$ from $-1.589\ \mathrm{km\,s^{-1}\,kpc^{-2}}$ to $-1.657\ \mathrm{km\,s^{-1}\,kpc^{-2}}$.

To assess the influence of spatial coverage, we remove each of the 11 VMC tiles containing at least 70 selected Cepheids in turn. Negative $h$ is preserved in both affine and quadratic fields. The largest tile, SMC\_4\_3, contains 1353 stars. Its exclusion gives affine $h=-1.059\ \mathrm{km\,s^{-1}\,kpc^{-2}}$ and quadratic $h=-0.913\ \mathrm{km\,s^{-1}\,kpc^{-2}}$. The quadratic BIC difference for adding depth dependence remains negative for all 11 tile exclusions (Table~\ref{tab:quadratic_tiles}); the affine exclusions are shown in Figure~\ref{fig:robustness_null}.

\begin{deluxetable}{lrrr}
\tablecaption{Quadratic-model VMC Tile Exclusion Tests\label{tab:quadratic_tiles}}
\tablehead{\colhead{Omitted tile} & \colhead{$N_{\mathrm{omitted}}$} & \colhead{$h$} & \colhead{$\Delta\mathrm{BIC}$}}
\startdata
SMC\_4\_3 & 1353 & $-0.913$ & $-66.14$ \\
SMC\_4\_4 & 981 & $-1.401$ & $-153.56$ \\
SMC\_5\_4 & 617 & $-1.468$ & $-183.38$ \\
SMC\_3\_3 & 268 & $-1.528$ & $-205.86$ \\
SMC\_3\_4 & 187 & $-1.455$ & $-178.73$ \\
SMC\_5\_3 & 161 & $-1.507$ & $-197.46$ \\
SMC\_3\_2 & 106 & $-1.519$ & $-191.25$ \\
SMC\_4\_2 & 91 & $-1.639$ & $-214.79$ \\
SMC\_6\_4 & 84 & $-1.508$ & $-200.39$ \\
SMC\_4\_5 & 82 & $-1.452$ & $-161.72$ \\
SMC\_5\_5 & 74 & $-1.503$ & $-200.86$ \\
\enddata
\tablecomments{$h$ is in $\mathrm{km\,s^{-1}\,kpc^{-2}}$; $\Delta\mathrm{BIC}=\mathrm{BIC}_{h\ne0}-\mathrm{BIC}_{h=0}$, so negative values favor depth dependence.}
\end{deluxetable}

Randomly removing 1353 stars in 40 trials, or removing the same number of stars in 40 trials matched in depth quintile and pulsation mode, does not weaken the quadratic $h$ as much as omitting SMC\_4\_3. The median $h$ values in the two sets of trials are $-1.531\ \mathrm{km\,s^{-1}\,kpc^{-2}}$ and $-1.522\ \mathrm{km\,s^{-1}\,kpc^{-2}}$, respectively. Shifting the PW distance moduli of SMC\_4\_3 by up to $\pm0.10$~mag also retains negative $h$, with BIC reductions of at least 198 for adding the depth term. Fitting the quadratic field to the other 2796 stars gives a held-out log-likelihood gain of 66.10 on the 1353 omitted stars when $h$ is included. The weaker gradient after excluding this tile is therefore not readily explained by the sample-size reduction alone. These are targeted diagnostics of a region identified in the tile-exclusion tests, not independent significance tests.

In 20 repeated five-fold spatial cross-validation partitions, adding $h$ improves the held-out likelihood in all 20 partitions in each velocity-field family (Table~\ref{tab:app_spatial_cv}).

\begin{deluxetable}{lrrr}
\tablecaption{Repeated Spatial Cross-validation of Velocity-field Models\label{tab:app_spatial_cv}}
\tablehead{\colhead{Extension} & \colhead{Median gain} & \colhead{10--90\%} & \colhead{$N_{+}/20$}}
\startdata
Affine $+h$ & 43.62 & $[37.48,52.76]$ & 20 \\
Quadratic $+h$ & 26.04 & $[21.87,31.19]$ & 20 \\
\enddata
\tablecomments{Gains are differences in held-out log likelihood per 1000 stars, summed over five spatial folds in each partition.}
\end{deluxetable}

Alternative reference centers give affine estimates of $h=-1.611$ (optical center) and $-1.632$ (H~I center). Using the rounded major-axis position angle of the depth-independent affine field (PA $127.0^\circ$; Section~\ref{subsec:global_kinematics}) gives $h=-1.866$, whereas using the axis perpendicular to the projected LMC direction gives $h=-0.174$. The much smaller magnitude in the perpendicular direction indicates that the inferred depth dependence is sensitive to the orientation of the adopted stretching axis. The major-axis direction is estimated from the same data; these are sensitivity tests along specified directions, not an independent search for the direction of maximum depth dependence. Fixed internal depth gradients in the line-of-sight velocity between $-5$~km~s$^{-1}$~kpc$^{-1}$ and $+5$~km~s$^{-1}$~kpc$^{-1}$ give affine $h$ between $-1.670$ and $-1.507$, and a freely fitted gradient gives $h=-1.383$. These proper-motion-only tests are not independent radial-velocity measurements. All $h$ values are in km~s$^{-1}$~kpc$^{-2}$.

Tightening the PW clipping threshold from $3.5\sigma$ to $3.0\sigma$ and $2.5\sigma$ leaves 4111 and 4020 stars, respectively, with quadratic $h=-1.559$ and $-1.613$. Removing up to 20\% of the sample based on the $J-K_{\mathrm{s}}$ color diagnostic likewise retains negative $h$ in both fields; at 80\% retention the affine and quadratic estimates are $-1.568\ \mathrm{km\,s^{-1}\,kpc^{-2}}$ and $-1.367\ \mathrm{km\,s^{-1}\,kpc^{-2}}$, respectively.

\subsection{Joint Proper-motion and Radial-velocity Fit}
\label{app:joint_rv}

To test the effect of internal line-of-sight motions, we augment the depth-dependent quadratic transverse field of Section~\ref{subsec:uncertainties} by a velocity component along the fixed $Z$ axis,
\begin{equation}
\begin{split}
v_Z(X,Y,Z)={}&a_Z+G_{ZX}X+G_{ZY}Y+G_{ZZ}Z\\
&+q_Z(X,Y)+cZr_{\parallel},
\end{split}
\end{equation}
where $q_Z$ contains the three quadratic sky-plane terms and $c$ is a free coefficient independent of $h$. All three internal velocity components are fitted jointly. Let $\mathbf Q=(\boldsymbol e_0,\boldsymbol n_0,\boldsymbol r_0)$ be the matrix with the three fixed basis vectors as columns, and let $\mathbf R_i$ have the local basis vectors $\boldsymbol e_i^{\mathsf T}$, $\boldsymbol n_i^{\mathsf T}$, and $\boldsymbol r_i^{\mathsf T}$ as rows. At a trial distance $D$, define
\begin{equation}
\mathbf A_i(D)=\mathrm{diag}\left(\frac{D_{\mathrm{SMC}}}{D},\frac{D_{\mathrm{SMC}}}{D},1\right)\mathbf R_i\mathbf Q.
\end{equation}
The observed vector (in velocity units) is $\boldsymbol y_i=\allowbreak{}(\kappa D_{\mathrm{SMC}}\mu_{\alpha*,i},\kappa D_{\mathrm{SMC}}\mu_{\delta,i},v_{\mathrm{RV},i})^{\mathsf T}$, with mean $\mathbf A_i(D)[\mathbf Q^{\mathsf T}\boldsymbol V_{\mathrm{sys}}+\boldsymbol v(X_i,Y_i,Z_i)]$. For stars without a usable radial velocity, the third component and corresponding covariance row and column are omitted.

The observational covariance consists of $(\kappa D_{\mathrm{SMC}})^2\mathbf C_{\mu,i}$ and, when available, the radial-velocity variance $\sigma_{\mathrm{RV},i}^2+\sigma_{\mathrm{add}}^2$, with no assumed observational covariance between proper motions and radial velocities. We fit a common positive-definite three-dimensional intrinsic velocity covariance $\mathbf C_{\mathrm{int}}$ through its Cholesky factor. The narrow component of the joint likelihood has covariance $\mathbf C_{\mathrm{obs},i}+\mathbf A_i\mathbf C_{\mathrm{int}}\mathbf A_i^{\mathsf T}$; the broad component adds $\sigma_{\mathrm{out}}^2\mathbf A_i\mathbf A_i^{\mathsf T}$. We retain the mixture fraction, broad-component dispersion, PW distance uncertainties, and five-node distance marginalization of Appendix~\ref{app:mixture_likelihood}.

For the single-star radial velocities, we use \texttt{radial\_velocity\_single} and its uncertainty \texttt{radial\_\allowbreak velocity\_\allowbreak single\_\allowbreak error} from \texttt{gaiadr4.all\_source\_rvs} \citep{2026arXiv261205093S}. We require \texttt{radial\_\allowbreak velocity\_\allowbreak single\_\allowbreak is\_\allowbreak valid} to be true, the velocity and its uncertainty to be finite, and the uncertainty to be strictly positive. The latter conditions ensure that a valid observational variance is available for the likelihood; no upper limit on the uncertainty is imposed. For the mean radial velocities from \texttt{gaiadr4.vari\_cepheid}, we use \texttt{average\_rv} and \texttt{average\_rv\_error}, applying the same finiteness and positive-uncertainty requirements. The catalog mean is derived from a Fourier model of the radial-velocity curve when available, or from the arithmetic mean of the measurements otherwise \citep{2026arXiv261203559R}; it should therefore not be assumed to be a pulsation-corrected systemic velocity for every Cepheid.

We use the 461 valid single-star radial velocities in the primary sample, including the five velocities outside the review interval of $[50,250]$~km~s$^{-1}$, and adopt $\sigma_{\mathrm{add}}=10$~km~s$^{-1}$ as a sensitivity-test allowance for pulsation and other unmodeled radial-velocity uncertainties, rather than a measured calibration. The remaining 3688 stars contribute only their proper-motion likelihoods. The fitted $h$ is $-1.523\ \mathrm{km\,s^{-1}\,kpc^{-2}}$, compared with $-1.497$ in the primary quadratic fit. Adopting $\sigma_{\mathrm{add}}=0$~km~s$^{-1}$ or 15~km~s$^{-1}$ gives $h=-1.523$ in either case (rounded); using only the 92 mean radial velocities from the Gaia DR4 Cepheid catalog, while retaining the proper motions of all 4149 stars, gives $h=-1.444$. Excluding the five flagged velocities while retaining all proper motions gives $h=-1.523$ (456 radial velocities). The joint fits therefore recover similar transverse depth coefficients under the adopted models. This comparison changes both the fitted velocity components and the intrinsic dispersion model, rather than isolating the effect of adding radial velocities alone. These comparisons are sensitivity tests of point estimates, not formal equivalence tests. The radial-velocity sample is incomplete and favors brighter Cepheids, so we do not use this fit to draw conclusions about the full three-dimensional deformation field in this work.

\subsection{Spatially Correlated Observational Errors}
\label{app:correlated_errors}

Spatially coherent astrometric or photometric errors can affect many stars together, so their influence is not necessarily reduced by increasing the sample size. To test whether these errors could produce an apparent depth dependence, we generate catalogs under the fitted affine or quadratic velocity field without the depth interaction. The simulations retain observed positions and individual error properties and include random intrinsic velocities, the outlier mixture, and PW distance errors.

As a conditional stress test for DR4, we adopt the earlier Gaia angular covariance prescription of \citet{2021MNRAS.505.5978V},
\begin{equation}
\begin{aligned}
V_\mu(\theta)&=10^{-6}\left[\frac{400}{1+\theta/0.3^\circ}+300\exp\left(-\frac{\theta}{12^\circ}\right)\right]\\
&\quad\times\mathrm{(mas\,yr^{-1})^2},
\end{aligned}
\label{eq:app_gaia_covariance}
\end{equation}
where $\theta$ denotes angular separation, with independent correlated-field draws for the two proper-motion components. A Cholesky factorization of the covariance matrix evaluated at the 4149 observed positions generates the spatially coherent errors. Independent Gaussian zero-point perturbations of 0.02~mag or 0.05~mag are applied to each of the 30 VMC tiles. The Gaia DR4 documentation (Section 4.6.3, Table 4.9; \url{https://gea.esac.esa.int/archive/documentation/GDR4/Data_processing/chap_cu3ast/sec_cu3ast_results/sec_cu3ast_syst.html}) reports that the rms proper-motion systematics estimated from quasars on angular scales above $1^\circ$ decrease from 13.4~$\mu$as~yr$^{-1}$ in DR3 to 4.1~$\mu$as~yr$^{-1}$ in DR4. We retain the unscaled EDR3 covariance prescription as a stress test with substantial correlated errors. The smoothed rms and the two-point covariance are different statistics, so the adopted kernel is not an empirically calibrated DR4 covariance model or a demonstrated upper bound at every angular separation.

For each star with measured PW distance $D_i$ and uncertainty $\sigma_{D,i}$, we draw a trial true distance $D_i^{\mathrm{true}}=\max(1\ \mathrm{kpc},D_i+\sigma_{D,i}\eta_i)$, where $\eta_i$ is a standard normal variate. The mock proper motion is generated from the fitted $h=0$ field at $D_i^{\mathrm{true}}$, including the systemic projection and the intrinsic velocity mixture. We add independent stellar measurement errors drawn from the reported two-dimensional Gaia covariance matrices and, in the correlated scenarios, the additional angularly correlated proper-motion field. For the distance supplied to the refit, we use $D_i^{\mathrm{mock}}=D_i10^{\delta_{t(i)}/5}$, where $\delta_{t(i)}$ is the common magnitude offset drawn for the VMC tile containing star $i$ (zero in simulations without tile offsets). The distance uncertainty is recalculated at $D_i^{\mathrm{mock}}$ using Appendix~\ref{app:distance_errors}. The latent distance used to generate the proper motion is therefore distinct from the PW distance supplied to the fit. This conditional construction retains the observed spatial sampling and observed PW distance distribution as its reference, rather than drawing a new population from a three-dimensional density model.

Each realization is refitted with the full distance-marginalized mixture likelihood. Results for the affine null field appear in Table~\ref{tab:app_null_simulations}.

\begin{deluxetable}{lrrr}
\tablecaption{Conditional Null Simulations for the Affine Depth Gradient\label{tab:app_null_simulations}}
\tablehead{\colhead{Scenario} & \colhead{$N_{\mathrm{sim}}$} & \colhead{$\sigma(h)$} & \colhead{$N_{\mathrm{extreme}}$}}
\startdata
Random errors only & 30 & 0.084 & 0 \\
Random + correlated Gaia errors & 30 & 0.112 & 0 \\
Gaia + VMC tiles (0.02~mag) & 100 & 0.135 & 0 \\
Gaia + VMC tiles (0.05~mag) & 40 & 0.186 & 0 \\
\enddata
\tablecomments{$\sigma(h)$ is the standard deviation of fitted $h$ in $\mathrm{km\,s^{-1}\,kpc^{-2}}$; $N_{\mathrm{extreme}}$ counts $|h_{\mathrm{sim}}|\geq|h_{\mathrm{obs}}|$ for $h_{\mathrm{obs}}=-1.589$.}
\end{deluxetable}

\begin{deluxetable*}{lrrrrr}
\tablecaption{Conditional Null Simulations for the Quadratic Velocity Field\label{tab:quadratic_null}}
\tablehead{\colhead{$\sigma_{\rm tile}$ (mag)} & \colhead{$N_{\rm sim}$} & \colhead{95\% range of $h_{\rm sim}$} & \colhead{$h_{\rm obs}$} & \colhead{$N_{|h|}$} & \colhead{$N_{\mathrm{BIC}}$}}
\startdata
0.02 & 100 & $[-0.204,+0.140]$ & $-1.497$ & 0 & 0 \\
0.05 & 40 & $[-0.325,+0.155]$ & $-1.497$ & 0 & 0 \\
\enddata
\tablecomments{$h$ is in $\mathrm{km\,s^{-1}\,kpc^{-2}}$. $N_{|h|}$ counts $|h_{\rm sim}|\geq|h_{\rm obs}|$; $N_{\mathrm{BIC}}$ counts simulated BIC differences at least as negative as the observed $-200.28$, where $\Delta\mathrm{BIC}=\mathrm{BIC}_{h\ne0}-\mathrm{BIC}_{h=0}$. Both scenarios include correlated Gaia errors.}
\end{deluxetable*}

None of the 200 affine or 140 quadratic conditional-null realizations reproduces the corresponding observed $|h|$. In the quadratic simulations, none reaches the observed BIC improvement either. These simulations test the specified noise and velocity-field assumptions and do not yield an exact tail probability or exclude other systematic effects.

\subsection{Alternative Depth Profiles}
\label{app:depth_profiles}

To test for a transition between two depth ranges, we compare the linear $S_{\mathrm{LMC}}(Z)=S_0+hZ$ model with a step profile,
\begin{equation}
T_{\mathrm{step}}(Z)=\Delta S_{\mathrm{step}}H(Z-Z_c),
\label{eq:app_step_profile}
\end{equation}
and a smooth profile,
\begin{equation}
T_{\mathrm{smooth}}(Z)=\frac{\Delta S_{\mathrm{tr}}}{2}\left[1+\tanh\left(\frac{Z-Z_c}{w}\right)\right],
\label{eq:app_smooth_profile}
\end{equation}
substituting $T(Z)r_{\parallel}\boldsymbol u_{\mathrm{LMC}}$ for the linear depth interaction term. Here $H$ is the Heaviside step function, $Z_c$ is the transition depth, $w$ controls the width of the smooth transition, and $\Delta S_{\mathrm{step}}$ and $\Delta S_{\mathrm{tr}}$ are the changes in stretching rate between the limiting near and far values. In both cases $T(Z)$ adds to the stretching rate of the underlying sky-plane field, which is position dependent for the quadratic model. The transition locations and widths are fixed for each candidate model; only the profile amplitudes are fitted in addition to the underlying field parameters.

For the smooth profiles we adopt $w=3$~kpc. At fixed $X$ and $Y$, the depth derivative of the stretching rate is
\begin{equation}
\frac{\partial S_{\mathrm{LMC}}}{\partial Z}=\frac{\Delta S_{\mathrm{tr}}}{2w}\operatorname{sech}^{2}\!\left(\frac{Z-Z_c}{w}\right).
\end{equation}
Its magnitude is largest at $Z=Z_c$; the interval over which the transition changes from 10\% to 90\% of its full amplitude is $2w\operatorname{arctanh}(0.8)\simeq6.6$~kpc. These are properties of the adopted profile, not independent measurements of the transition depth or width.

For the discontinuous step, the distance integral is split at $D_{\mathrm{cut},i}=(D_{\mathrm{SMC}}+Z_c)/(\boldsymbol r_i\cdot\boldsymbol r_0)$. In the cumulative probability coordinate of the Gaussian distance distribution, we integrate separately over the intervals below and above the probability at $D_{\mathrm{cut},i}$, using 32 Gauss--Legendre nodes on each side with weights proportional to the probability mass of each interval. Increasing this to 48 nodes per side changes the full-sample step-model BIC by less than 0.3 in either family. At $Z_c=0$, the step reduces BIC relative to the linear depth profile by 49.82 in the affine field and 34.80 in the quadratic field.

Table~\ref{tab:app_depth_cv} gives the fitted transition amplitudes and BIC differences relative to the corresponding linear profile, together with the numerical cross-validation results shown in Figure~\ref{fig:depth_profiles}. All six alternative profiles have lower full-sample BIC than their respective linear profiles under the adopted numerical integration and fixed transition parameters. The negative amplitudes represent a decrease in stretching rate from the near to the far limiting value at fixed sky-plane position; they are not differences between the spatially matched samples. The amplitudes of the smooth profiles are asymptotic changes for the specified functions, not direct measurements at infinite depth. For each of 20 spatial partitions, 20 $k$-means blocks in gnomonic coordinates are assigned to three folds, and the same withheld stars are used for comparing profiles within each partition. The largest median gains are obtained for the smooth profiles in both families; the tested locations and widths do not establish a unique transition shape.

\begin{deluxetable*}{llrrrrr}
\tablecaption{Full-sample Fits and Spatial Cross-validation of Alternative Depth Profiles\label{tab:app_depth_cv}}
\tablehead{\colhead{Sky-plane field} & \colhead{Profile} & \colhead{$A_{\mathrm{tr}}$} & \colhead{$\Delta\mathrm{BIC}$} & \colhead{Median gain} & \colhead{10--90\%} & \colhead{$N_+/20$}}
\startdata
Affine & Step ($Z_c=0$) & $-20.67$ & $-49.82$ & $8.06$ & $[3.20,14.14]$ & 20 \\
Affine & Tanh ($Z_c=0$) & $-25.66$ & $-66.55$ & $9.83$ & $[7.07,12.60]$ & 20 \\
Affine & Tanh ($Z_c=-2$) & $-26.89$ & $-92.97$ & $12.77$ & $[7.34,14.38]$ & 20 \\
Quadratic & Step ($Z_c=0$) & $-20.61$ & $-34.80$ & $3.33$ & $[-3.89,19.78]$ & 15 \\
Quadratic & Tanh ($Z_c=0$) & $-27.19$ & $-55.43$ & $6.95$ & $[1.12,17.71]$ & 19 \\
Quadratic & Tanh ($Z_c=-2$) & $-28.16$ & $-76.80$ & $6.81$ & $[-5.42,18.75]$ & 15 \\
\enddata
\tablecomments{$A_{\mathrm{tr}}$ denotes the fitted far-minus-near limiting amplitude ($\Delta S_{\mathrm{step}}$ or $\Delta S_{\mathrm{tr}}$) of the step or smooth profile, in km~s$^{-1}$~kpc$^{-1}$. $\Delta\mathrm{BIC}=\mathrm{BIC}_{\mathrm{profile}}-\mathrm{BIC}_{\mathrm{linear}}$ uses full-sample fits within the same sky-plane model family. Gains are held-out log-likelihood differences per 1000 stars over 20 spatially blocked three-fold partitions. Smooth profiles use $w=3$~kpc. Transition depths and widths are fixed and are in kpc. The comparisons are conditional on the tested profiles.}
\end{deluxetable*}

\subsection{Pulsation Mode and Period Dependence}
\label{app:period_dependence}

The pulsation period of a classical Cepheid is related to its age, with longer-period Cepheids generally being younger within a given pulsation mode (e.g., \citealt{2017MNRAS.472..808R}). Spatial variations in period and pulsation-mode distributions may therefore introduce apparent depth dependence if stellar kinematics vary with age. To assess this possibility, we repeat the distance-marginalized mixture-likelihood fits of Appendix~\ref{app:mixture_likelihood} separately for the 2460 fundamental-mode (F) and 1603 first-overtone (1O) Cepheids. The 86 second-overtone stars are retained in the primary analysis but are not fitted separately here. The F sample is also divided at $\log_{10}(P/\mathrm{day})=0.47$, the adopted PW calibration break. The Pearson correlations of $\log_{10}(P/\mathrm{day})$ with PW distance are $-0.009$ and $-0.041$ for F and 1O, respectively. These small global correlations do not exclude local correlations.

For the F and 1O samples separately, define $p_i=\log_{10}(P_i/\mathrm{day})-\langle\log_{10}(P/\mathrm{day})\rangle$, where the mean is taken over the fitted mode. In each sky-plane model family, we allow all underlying velocity-field coefficients (constant, linear, and, where applicable, quadratic terms) to vary linearly with $p_i$, leaving the depth interaction coefficient $h$ common:
\begin{equation}
\boldsymbol v_\perp=\boldsymbol F_0(X,Y,Z)+p_i\boldsymbol F_P(X,Y,Z)+hZr_{\parallel}\boldsymbol u_{\mathrm{LMC}}.
\label{eq:period_field}
\end{equation}
Here $\boldsymbol F_0$ and $\boldsymbol F_P$ have the same affine or sky-plane quadratic basis without the depth interaction. We also fit $\ln(\sigma_{\mathrm{int}}/1\,\mathrm{km\,s^{-1}})=a+bp_i$. All other likelihood and distance-error assumptions are retained. These fits use an analytic likelihood score. For this additional analysis, approximate intervals are obtained by a first-order likelihood-score bootstrap, distinct from the fixed-weight GLS linearization in Appendix~\ref{app:spatial_bootstrap}. We partition the full sample into 24 spatial blocks using k-means++ initialization on the gnomonic coordinates and retain these blocks for all subsets. In each of 1600 replicates, 24 blocks are sampled with replacement. If $m_b$ is the multiplicity of block $b$, $s_b$ its summed likelihood score and $H$ the observed negative-log-likelihood Hessian at the fit, the parameter displacement is approximated by $H^{-1}\sum_b(m_b-1)s_b$. The central 95\% of the resulting draws gives the reported approximate interval, rather than an interval from full nonlinear refits.

\begin{deluxetable*}{lrcccc}
\tablecaption{Pulsation-mode and Period Sensitivity of the Depth Coefficient\label{tab:period_sensitivity}}
\tablehead{\colhead{Sample} & \colhead{$N$} & \colhead{Affine $h$} & \colhead{95\% interval} & \colhead{Quadratic $h$} & \colhead{95\% interval}}
\startdata
F & 2460 & $-1.566$ & $[-2.19,-0.90]$ & $-1.788$ & $[-2.57,-0.97]$ \\
1O & 1603 & $-1.511$ & $[-2.08,-0.88]$ & $-1.331$ & $[-1.89,-0.79]$ \\
F ($\log P<0.47$) & 1702 & $-1.602$ & $[-2.12,-1.06]$ & $-1.828$ & $[-2.57,-1.05]$ \\
F ($\log P\geq0.47$) & 758 & $-1.928$ & $[-3.99,0.23]$ & $-1.969$ & $[-3.57,-0.30]$ \\
F + period terms & 2460 & $-1.615$ & $[-2.19,-1.01]$ & $-1.887$ & $[-2.65,-1.06]$ \\
1O + period terms & 1603 & $-1.579$ & $[-2.16,-0.93]$ & $-1.375$ & $[-1.95,-0.82]$ \\
\enddata
\tablecomments{$h$ is in km~s$^{-1}$~kpc$^{-2}$. The period terms allow the underlying velocity-field coefficients other than $h$ and the logarithm of the intrinsic velocity dispersion to vary linearly with centered logarithmic period. The intervals are from the first-order spatial likelihood-score bootstrap.}
\end{deluxetable*}

All point estimates of $h$ in Table~\ref{tab:period_sensitivity} are negative; only the affine fit to the long-period F subset has an approximate 95\% interval containing zero. For the period-dependent models, adding $h$ reduces the BIC by 167.91 and 119.84 in the affine and quadratic F fits, and by 131.49 and 78.76 in the corresponding 1O fits. As a further check for F Cepheids, replacing $h$ by $h_0+h_Pp_i$ gives $h_P$ values of 0.541 and 0.256, with approximate 95\% intervals $[-0.94,2.13]$ and $[-1.46,2.04]$, respectively, all in units of km~s$^{-1}$~kpc$^{-2}$ per dex. The additional coefficient increases the BIC by 5.75 and 7.50 relative to the corresponding period-dependent model with constant $h$. The data do not require this additional interaction; these intervals do not establish that the depth gradient is exactly independent of period.

As a separate test, we split each mode at its median PW distance and match near and far stars in the same $0.6^\circ$ gnomonic sky cells and 0.2-dex logarithmic-period bins, retaining strata with at least two stars on each side. We randomly select equal numbers within each stratum without replacement, using a fixed random seed. Table~\ref{tab:period_matched_near_far} summarizes the matched samples and their independent affine fits. The intervals for the stretching-rate differences use the same 1600 block-multiplicity draws for the near and far fits.

\begin{deluxetable*}{lrr}
\tablecaption{Near--Far Stretching after Matching Sky Position and Period\label{tab:period_matched_near_far}}
\tablehead{\colhead{Quantity} & \colhead{Fundamental mode} & \colhead{First overtone}}
\startdata
Stars per side & 632 & 367 \\
Common sky--period strata & 70 & 56 \\
Mean near-side distance (kpc) & 58.98 & 59.03 \\
Mean far-side distance (kpc) & 65.33 & 65.67 \\
Mean near-side $\log_{10}(P/\mathrm{day})$ & 0.3404 & 0.1265 \\
Mean far-side $\log_{10}(P/\mathrm{day})$ & 0.3428 & 0.1289 \\
$S_{\mathrm{near}}$ & 23.56 & 24.39 \\
$S_{\mathrm{far}}$ & 5.66 & 1.77 \\
$\Delta S$ & 17.90 & 22.62 \\
Approximate 95\% interval for $\Delta S$ & $[9.66,25.74]$ & $[14.07,31.35]$ \\
\enddata
\tablecomments{Stretching rates and their differences are in km~s$^{-1}$~kpc$^{-1}$. The approximate intervals are obtained from paired spatial likelihood-score bootstrap draws.}
\end{deluxetable*}

The near--far stretching contrast persists after matching both angular and period distributions within each pulsation mode. Given the period--age relation of classical Cepheids, this result argues against differences in stellar age distributions as the sole explanation for the observed depth dependence. Period matching does not guarantee identical age distributions, because individual Cepheid ages also depend on metallicity, color, and evolutionary state. These tests do not establish that the depth dependence is independent of age.

\section*{AI Use Disclosure}
OpenAI ChatGPT was used to assist with manuscript drafting, language editing, literature searches, reference checking, analysis code development, numerical analyses, and figure preparation. The author takes full responsibility for the scientific content, methodology, results, figures, and references presented in this work.

\bibliographystyle{aasjournalv7.1}
\bibliography{sample702}

\begin{thebibliography}{}
\expandafter\ifx\csname natexlab\endcsname\relax\def\natexlab#1{#1}\fi
\providecommand{\url}[1]{\href{#1}{#1}}
\providecommand{\dodoi}[1]{doi:~\href{http://doi.org/#1}{\nolinkurl{#1}}}
\providecommand{\doeprint}[1]{\href{http://ascl.net/#1}{\nolinkurl{http://ascl.net/#1}}}
\providecommand{\doarXiv}[1]{\href{https://arxiv.org/abs/#1}{\nolinkurl{https://arxiv.org/abs/#1}}}

\bibitem[{A. {Almeida} {et~al.}(2024){Almeida}, {Majewski}, {Nidever}, {Olsen},
  {Monachesi}, {Kallivayalil}, {Hasselquist}, {Choi}, {Povick}, {Wilson}, \&
  et~al.}]{2024MNRAS.529.3858A}
{Almeida}, A., {Majewski}, S.~R., {Nidever}, D.~L., {et~al.} 2024,
  \bibinfo{title}{{Exploring the origin of the distance bimodality of stars in
  the periphery of the Small Magellanic Cloud with APOGEE and Gaia},} \mnras,
  529, 3858, \dodoi{10.1093/mnras/stae373}

\bibitem[{{}{Astropy Collaboration} {et~al.}(2013){Astropy Collaboration},
  {Robitaille}, {Tollerud}, {Greenfield}, {Droettboom}, {Bray}, {Aldcroft},
  {Davis}, {Ginsburg}, {Price-Whelan}, \& et~al.}]{2013A&A...558A..33A}
{Astropy Collaboration}, {Robitaille}, T.~P., {Tollerud}, E.~J., {et~al.} 2013,
  \bibinfo{title}{{Astropy: A community Python package for astronomy},} \aap,
  558, A33, \dodoi{10.1051/0004-6361/201322068}

\bibitem[{{}{Astropy Collaboration} {et~al.}(2018){Astropy Collaboration},
  {Price-Whelan}, {Sip{\H{o}}cz}, {G{\"u}nther}, {Lim}, {Crawford}, {Conseil},
  {Shupe}, {Craig}, {Dencheva}, \& et~al.}]{2018AJ....156..123A}
{Astropy Collaboration}, {Price-Whelan}, A.~M., {Sip{\H{o}}cz}, B.~M., {et~al.}
  2018, \bibinfo{title}{{The Astropy Project: Building an Open-science Project
  and Status of the v2.0 Core Package},} \aj, 156, 123,
  \dodoi{10.3847/1538-3881/aabc4f}

\bibitem[{{}{Astropy Collaboration} {et~al.}(2022){Astropy Collaboration},
  {Price-Whelan}, {Lim}, {Earl}, {Starkman}, {Bradley}, {Shupe}, {Patil},
  {Corrales}, {Brasseur}, \& et~al.}]{2022ApJ...935..167A}
{Astropy Collaboration}, {Price-Whelan}, A.~M., {Lim}, P.~L., {et~al.} 2022,
  \bibinfo{title}{{The Astropy Project: Sustaining and Growing a
  Community-oriented Open-source Project and the Latest Major Release (v5.0) of
  the Core Package},} \apj, 935, 167, \dodoi{10.3847/1538-4357/ac7c74}

\bibitem[{M.-R.~L. {Cioni} {et~al.}(2011){Cioni}, {Clementini}, {Girardi},
  {Guandalini}, {Gullieuszik}, {Miszalski}, {Moretti}, {Ripepi}, {Rubele},
  {Bagheri}, \& et~al.}]{2011A&A...527A.116C}
{Cioni}, M.-R.~L., {Clementini}, G., {Girardi}, L., {et~al.} 2011,
  \bibinfo{title}{{The VMC survey. I. Strategy and first data},} \aap, 527,
  A116, \dodoi{10.1051/0004-6361/201016137}

\bibitem[{M. {De Leo} {et~al.}(2020){De Leo}, {Carrera}, {No{\"e}l}, {Read},
  {Erkal}, \& {Gallart}}]{2020MNRAS.495...98D}
{De Leo}, M., {Carrera}, R., {No{\"e}l}, N. E.~D., {et~al.} 2020,
  \bibinfo{title}{{Revealing the tidal scars of the Small Magellanic Cloud},}
  \mnras, 495, 98, \dodoi{10.1093/mnras/staa1122}

\bibitem[{S. {Deb} {et~al.}(2019){Deb}, {Kurbah}, {Singh}, {Kanbur}, {Ngeow},
  {Medhi}, \& {Kumar}}]{2019MNRAS.489.3725D}
{Deb}, S., {Kurbah}, K., {Singh}, H.~P., {et~al.} 2019,
  \bibinfo{title}{{Morphology of the Small Magellanic Cloud using
  multiwavelength photometry of classical Cepheids},} \mnras, 489, 3725,
  \dodoi{10.1093/mnras/stz2328}

\bibitem[{S.~R. {Dhanush} {et~al.}(2025){Dhanush}, {Subramaniam}, \&
  {Subramanian}}]{2025ApJ...980...73D}
{Dhanush}, S.~R., {Subramaniam}, A., \& {Subramanian}, S. 2025,
  \bibinfo{title}{{Unraveling the Kinematic and Morphological Evolution of the
  Small Magellanic Cloud},} \apj, 980, 73, \dodoi{10.3847/1538-4357/ada55f}

\bibitem[{J.~D. {Diaz} {\&} K. {Bekki}(2012){Diaz} \&
  {Bekki}}]{2012ApJ...750...36D}
{Diaz}, J.~D., \& {Bekki}, K. 2012, \bibinfo{title}{{The Tidal Origin of the
  Magellanic Stream and the Possibility of a Stellar Counterpart},} \apj, 750,
  36, \dodoi{10.1088/0004-637X/750/1/36}

\bibitem[{C. {Fabricius} {et~al.}(2026){Fabricius}, {Babusiaux}, {Luri},
  {Manteiga}, {Muraveva}, {Reyl{\'e}}, {Spoto}, {Vallenari}, {Anders},
  {Antoja}, \& et~al.}]{2026arXiv261202792F}
{Fabricius}, C., {Babusiaux}, C., {Luri}, X., {et~al.} 2026,
  \bibinfo{title}{{Gaia Data Release 4 Catalogue validation},} arXiv e-prints,
  arXiv:2612.02792.
\newblock \doarXiv{2612.02792}

\bibitem[{{}{Gaia Collaboration} {et~al.}(2026{\natexlab{a}}){Gaia
  Collaboration}, {Brown}, {Vallenari}, {Sahlmann}, {de Bruijne}, {Prusti},
  {et~al.}}]{2026arXiv261206191G}
{Gaia Collaboration}, {Brown}, A.~G.~A., {Vallenari}, A., {et~al.}
  2026{\natexlab{a}}, \bibinfo{title}{{Gaia Data Release 4. Content and
  Properties},} arXiv e-prints, arXiv:2612.06191,
  \dodoi{10.48550/arXiv.2612.06191}

\bibitem[{{}{Gaia Collaboration} {et~al.}(2016){Gaia Collaboration}, {Prusti},
  {de Bruijne}, {Brown}, {Vallenari}, {Babusiaux}, {Bailer-Jones}, {Bastian},
  {Biermann}, {Evans}, \& et~al.}]{2016A&A...595A...1G}
{Gaia Collaboration}, {Prusti}, T., {de Bruijne}, J.~H.~J., {et~al.} 2016,
  \bibinfo{title}{{The Gaia mission},} \aap, 595, A1,
  \dodoi{10.1051/0004-6361/201629272}

\bibitem[{{}{Gaia Collaboration} {et~al.}(2021){Gaia Collaboration}, {Luri},
  {Chemin}, {Clementini}, {Delgado}, {McMillan}, {Romero-G{\'o}mez},
  {Balbinot}, {Castro-Ginard}, {Mor}, \& et~al.}]{2021A&A...649A...7G}
{Gaia Collaboration}, {Luri}, X., {Chemin}, L., {et~al.} 2021,
  \bibinfo{title}{{Gaia Early Data Release 3. Structure and properties of the
  Magellanic Clouds},} \aap, 649, A7, \dodoi{10.1051/0004-6361/202039588}

\bibitem[{{}{Gaia Collaboration} {et~al.}(2023){Gaia Collaboration},
  {Vallenari}, {Brown}, {Prusti}, {de Bruijne}, {Arenou}, {Babusiaux},
  {Biermann}, {Creevey}, {Ducourant}, \& et~al.}]{2023A&A...674A...1G}
{Gaia Collaboration}, {Vallenari}, A., {Brown}, A.~G.~A., {et~al.} 2023,
  \bibinfo{title}{{Gaia Data Release 3. Summary of the content and survey
  properties},} \aap, 674, A1, \dodoi{10.1051/0004-6361/202243940}

\bibitem[{{}{Gaia Collaboration} {et~al.}(2026{\natexlab{b}}){Gaia
  Collaboration}, {Jim{\'e}nez-Arranz}, {Fouesneau}, {McMillan}, {Chemin},
  {Navarrete}, {Sch{\"o}lch}, {Hatzidimitriou}, {Lobel}, {Semczuk}, \&
  et~al.}]{2026arXiv261204025G}
{Gaia Collaboration}, {Jim{\'e}nez-Arranz}, {\'O}., {Fouesneau}, M., {et~al.}
  2026{\natexlab{b}}, \bibinfo{title}{{Gaia Data Release 4: From the Magellanic
  Clouds to M31 and M33},} arXiv e-prints, arXiv:2612.04025.
\newblock \doarXiv{2612.04025}

\bibitem[{A. {Ginsburg} {et~al.}(2019){Ginsburg}, {Sip{\H{o}}cz}, {Brasseur},
  {Cowperthwaite}, {Craig}, {Deil}, {Guillochon}, {Guzman}, {Liedtke}, {Lian
  Lim}, \& et~al.}]{2019AJ....157...98G}
{Ginsburg}, A., {Sip{\H{o}}cz}, B.~M., {Brasseur}, C.~E., {et~al.} 2019,
  \bibinfo{title}{{astroquery: An Astronomical Web-querying Package in
  Python},} \aj, 157, 98, \dodoi{10.3847/1538-3881/aafc33}

\bibitem[{D. {Graczyk} {et~al.}(2020){Graczyk}, {Pietrzy{\'n}ski}, {Thompson},
  {Gieren}, {Zgirski}, {Villanova}, {G{\'o}rski}, {Wielg{\'o}rski},
  {Karczmarek}, {Narloch}, \& et~al.}]{2020ApJ...904...13G}
{Graczyk}, D., {Pietrzy{\'n}ski}, G., {Thompson}, I.~B., {et~al.} 2020,
  \bibinfo{title}{{A Distance Determination to the Small Magellanic Cloud with
  an Accuracy of Better than Two Percent Based on Late-type Eclipsing Binary
  Stars},} \apj, 904, 13, \dodoi{10.3847/1538-4357/abbb2b}

\bibitem[{C.~R. {Harris} {et~al.}(2020){Harris}, {Millman}, {van der Walt},
  {Gommers}, {Virtanen}, {Cournapeau}, {Wieser}, {Taylor}, {Berg}, {Smith}, \&
  et~al.}]{2020Natur.585..357H}
{Harris}, C.~R., {Millman}, K.~J., {van der Walt}, S.~J., {et~al.} 2020,
  \bibinfo{title}{{Array programming with NumPy},} \nat, 585, 357,
  \dodoi{10.1038/s41586-020-2649-2}

\bibitem[{J. {Hern{\'a}ndez} {et~al.}(2026){Hern{\'a}ndez}, {Lindegren},
  {Klioner}, {Bastian}, {Bombrun}, {Crowley}, {Gerlach}, {Ramos-Lerate},
  {Steidelm{\"u}ller}, {Casta{\~n}eda}, \& et~al.}]{2026arXiv261203167H}
{Hern{\'a}ndez}, J., {Lindegren}, L., {Klioner}, S., {et~al.} 2026,
  \bibinfo{title}{{Gaia Data Release 4: The astrometric solution},} arXiv
  e-prints, arXiv:2612.03167.
\newblock \doarXiv{2612.03167}

\bibitem[{J.~D. {Hunter}(2007){Hunter}}]{2007CSE.....9...90H}
{Hunter}, J.~D. 2007, \bibinfo{title}{{Matplotlib: A 2D Graphics Environment},}
  Computing in Science and Engineering, 9, 90, \dodoi{10.1109/MCSE.2007.55}

\bibitem[{A.~M. {Jacyszyn-Dobrzeniecka} {et~al.}(2016){Jacyszyn-Dobrzeniecka},
  {Skowron}, {Mr{\'o}z}, {Skowron}, {Soszy{\'n}ski}, {Udalski}, {Pietrukowicz},
  {Koz{\l}owski}, {Wyrzykowski}, {Poleski}, \& et~al.}]{2016AcA....66..149J}
{Jacyszyn-Dobrzeniecka}, A.~M., {Skowron}, D.~M., {Mr{\'o}z}, P., {et~al.}
  2016, \bibinfo{title}{{OGLE-ing the Magellanic System: Three-Dimensional
  Structure of the Clouds and the Bridge Using Classical Cepheids},} \actaa,
  66, 149, \dodoi{10.48550/arXiv.1602.09141}

\bibitem[{D. {James} {et~al.}(2021){James}, {Subramanian}, {Omkumar}, {Mary},
  {Bekki}, {Cioni}, {de Grijs}, {El Youssoufi}, {Kartha}, {Niederhofer}, \&
  et~al.}]{2021MNRAS.508.5854J}
{James}, D., {Subramanian}, S., {Omkumar}, A.~O., {et~al.} 2021,
  \bibinfo{title}{{Presence of red giant population in the foreground stellar
  substructure of the Small Magellanic Cloud},} \mnras, 508, 5854,
  \dodoi{10.1093/mnras/stab2873}

\bibitem[{T. {Kluyver} {et~al.}(2016){Kluyver}, {Ragan-Kelley}, {P{\'e}rez},
  {Granger}, {Bussonnier}, {Frederic}, {Kelley}, {Hamrick}, {Grout}, {Corlay},
  \& et~al.}]{2016ppap.book...87K}
{Kluyver}, T., {Ragan-Kelley}, B., {P{\'e}rez}, F., {et~al.} 2016,
  \bibinfo{title}{{Jupyter Notebooks{\textemdash}a publishing format for
  reproducible computational workflows},} in Positioning and Power in Academic
  Publishing: Players, Agents and Agendas (IOS Press), 87--90,
  \dodoi{10.3233/978-1-61499-649-1-87}

\bibitem[{H.~S. {Leavitt}(1908){Leavitt}}]{1908AnHar..60...87L}
{Leavitt}, H.~S. 1908, \bibinfo{title}{{1777 variables in the Magellanic
  Clouds},} Annals of Harvard College Observatory, 60, 87

\bibitem[{H.~S. {Leavitt} {\&} E.~C. {Pickering}(1912){Leavitt} \&
  {Pickering}}]{1912HarCi.173....1L}
{Leavitt}, H.~S., \& {Pickering}, E.~C. 1912, \bibinfo{title}{{Periods of 25
  Variable Stars in the Small Magellanic Cloud.},} Harvard College Observatory
  Circular, 173, 1

\bibitem[{L. {Lindegren} {et~al.}(2021){Lindegren}, {Klioner}, {Hern{\'a}ndez},
  {Bombrun}, {Ramos-Lerate}, {Steidelm{\"u}ller}, {Bastian}, {Biermann}, {de
  Torres}, {Gerlach}, \& et~al.}]{2021A&A...649A...2L}
{Lindegren}, L., {Klioner}, S.~A., {Hern{\'a}ndez}, J., {et~al.} 2021,
  \bibinfo{title}{{Gaia Early Data Release 3. The astrometric solution},} \aap,
  649, A2, \dodoi{10.1051/0004-6361/202039709}

\bibitem[{B.~F. {Madore}(1982){Madore}}]{1982ApJ...253..575M}
{Madore}, B.~F. 1982, \bibinfo{title}{{The period-luminosity relation. IV.
  Intrinsic relations and reddenings for the Large Magellanic Cloud
  Cepheids.},} \apj, 253, 575, \dodoi{10.1086/159659}

\bibitem[{W. {McKinney}(2010){McKinney}}]{2010scpy.soft.....M}
{McKinney}, W. 2010, \bibinfo{title}{{Data Structures for Statistical Computing
  in Python},} in Proceedings of the 9th Python in Science Conference, 56--61,
  \dodoi{10.25080/Majora-92bf1922-00a}

\bibitem[{C.~E. {Murray} {et~al.}(2024){Murray}, {Hasselquist}, {Peek},
  {Lindberg}, {Almeida}, {Choi}, {Craig}, {D{\'e}nes}, {Dickey}, {Di Teodoro},
  \& et~al.}]{2024ApJ...962..120M}
{Murray}, C.~E., {Hasselquist}, S., {Peek}, J. E.~G., {et~al.} 2024,
  \bibinfo{title}{{A Galactic Eclipse: The Small Magellanic Cloud Is Forming
  Stars in Two Superimposed Systems},} \apj, 962, 120,
  \dodoi{10.3847/1538-4357/ad1591}

\bibitem[{S. {Nakano} {\&} K. {Tachihara}(2025){Nakano} \&
  {Tachihara}}]{2025ApJ...985L...5N}
{Nakano}, S., \& {Tachihara}, K. 2025, \bibinfo{title}{{Dual Directional
  Expansion of Classical Cepheids in the Small Magellanic Cloud Revealed by
  Gaia Data Release 3},} \apjl, 985, L5, \dodoi{10.3847/2041-8213/adce0b}

\bibitem[{S. {Nakano} {et~al.}(2025){Nakano}, {Tachihara}, \&
  {Tamashiro}}]{2025ApJS..277...62N}
{Nakano}, S., {Tachihara}, K., \& {Tamashiro}, M. 2025,
  \bibinfo{title}{{Evidence of Galactic Interaction in the Small Magellanic
  Cloud Probed by Gaia-selected Massive Star Candidates},} \apjs, 277, 62,
  \dodoi{10.3847/1538-4365/adb8de}

\bibitem[{F. {Niederhofer} {et~al.}(2021){Niederhofer}, {Cioni}, {Rubele},
  {Schmidt}, {Diaz}, {Matijev{\u{i}}c}, {Bekki}, {Bell}, {de Grijs}, {El
  Youssoufi}, \& et~al.}]{2021MNRAS.502.2859N}
{Niederhofer}, F., {Cioni}, M.-R.~L., {Rubele}, S., {et~al.} 2021,
  \bibinfo{title}{{The VMC survey - XLI. Stellar proper motions within the
  Small Magellanic Cloud},} \mnras, 502, 2859, \dodoi{10.1093/mnras/stab206}

\bibitem[{A.~O. {Omkumar} {et~al.}(2021){Omkumar}, {Subramanian},
  {Niederhofer}, {Diaz}, {Cioni}, {El Youssoufi}, {Bekki}, {de Grijs}, \& {van
  Loon}}]{2021MNRAS.500.2757O}
{Omkumar}, A.~O., {Subramanian}, S., {Niederhofer}, F., {et~al.} 2021,
  \bibinfo{title}{{Gaia view of a stellar sub-structure in front of the Small
  Magellanic Cloud},} \mnras, 500, 2757, \dodoi{10.1093/mnras/staa3085}

\bibitem[{F. {Pedregosa} {et~al.}(2011){Pedregosa}, {Varoquaux}, {Gramfort},
  {Michel}, {Thirion}, {Grisel}, {Blondel}, {M{\"u}ller}, {Nothman}, {Louppe},
  \& et~al.}]{2011JMLR...12.2825P}
{Pedregosa}, F., {Varoquaux}, G., {Gramfort}, A., {et~al.} 2011,
  \bibinfo{title}{{Scikit-learn: Machine Learning in Python},} Journal of
  Machine Learning Research, 12, 2825, \dodoi{10.48550/arXiv.1201.0490}

\bibitem[{H. {Rathore} {et~al.}(2026){Rathore}, {Besla}, {van der Marel}, \&
  {Kallivayalil}}]{2026ApJ..1000...50R}
{Rathore}, H., {Besla}, G., {van der Marel}, R.~P., \& {Kallivayalil}, N. 2026,
  \bibinfo{title}{{A Galactic Transformation{\textemdash}Understanding the
  SMC's Structural and Kinematic Disequilibrium},} \apj, 1000, 50,
  \dodoi{10.3847/1538-4357/ae4507}

\bibitem[{V. {Ripepi} {et~al.}(2017){Ripepi}, {Cioni}, {Moretti}, {Marconi},
  {Bekki}, {Clementini}, {de Grijs}, {Emerson}, {Groenewegen}, {Ivanov}, \&
  et~al.}]{2017MNRAS.472..808R}
{Ripepi}, V., {Cioni}, M.-R.~L., {Moretti}, M.~I., {et~al.} 2017,
  \bibinfo{title}{{The VMC survey - XXV. The 3D structure of the Small
  Magellanic Cloud from Classical Cepheids},} \mnras, 472, 808,
  \dodoi{10.1093/mnras/stx2096}

\bibitem[{V. {Ripepi} {et~al.}(2026){Ripepi}, {Molinaro}, {Clementini},
  {Leccia}, {Marconi}, {Garofalo}, {Molnar}, {Musella}, {Plachy}, {Sartoretti},
  \& et~al.}]{2026arXiv261203559R}
{Ripepi}, V., {Molinaro}, R., {Clementini}, G., {et~al.} 2026,
  \bibinfo{title}{{Gaia Data Release 4 - Specific processing and validation of
  all-sky RR Lyrae and Cepheid stars - The Cepheid sample},} arXiv e-prints,
  arXiv:2612.03559.
\newblock \doarXiv{2612.03559}

\bibitem[{P. {Sartoretti} {et~al.}(2026){Sartoretti}, {Blomme}, {Guerrier},
  {Katz}, {Panuzzo}, {Seabroke}, {et~al.}}]{2026arXiv261205093S}
{Sartoretti}, P., {Blomme}, R., {Guerrier}, A., {et~al.} 2026,
  \bibinfo{title}{{Gaia Data Release 4. Derivation and publication of the RVS
  data products},} arXiv e-prints, arXiv:2612.05093,
  \dodoi{10.48550/arXiv.2612.05093}

\bibitem[{G. {Schwarz}(1978){Schwarz}}]{1978AnSta...6..461S}
{Schwarz}, G. 1978, \bibinfo{title}{{Estimating the Dimension of a Model},}
  Annals of Statistics, 6, 461

\bibitem[{I. {Soszy{\'n}ski} {et~al.}(2015){Soszy{\'n}ski}, {Udalski},
  {Szyma{\'n}ski}, {Skowron}, {Pietrzy{\'n}ski}, {Poleski}, {Pietrukowicz},
  {Skowron}, {Mr{\'o}z}, {Koz{\l}owski}, \& et~al.}]{2015AcA....65..297S}
{Soszy{\'n}ski}, I., {Udalski}, A., {Szyma{\'n}ski}, M.~K., {et~al.} 2015,
  \bibinfo{title}{{The OGLE Collection of Variable Stars. Classical Cepheids in
  the Magellanic System},} \actaa, 65, 297, \dodoi{10.48550/arXiv.1601.01318}

\bibitem[{E. {Vasiliev} {\&} H. {Baumgardt}(2021){Vasiliev} \&
  {Baumgardt}}]{2021MNRAS.505.5978V}
{Vasiliev}, E., \& {Baumgardt}, H. 2021, \bibinfo{title}{{Gaia EDR3 view on
  galactic globular clusters},} \mnras, 505, 5978,
  \dodoi{10.1093/mnras/stab1475}

\bibitem[{S. {Vijayasree} {et~al.}(2026){Vijayasree}, {Niederhofer}, {Cioni},
  {van Loon}, {Bekki}, {de Grijs}, {Subramanian}, {Kacharov}, {Omkumar},
  {Cullinane}, \& et~al.}]{2026A&A...710L..20V}
{Vijayasree}, S., {Niederhofer}, F., {Cioni}, M.-R.~L., {et~al.} 2026,
  \bibinfo{title}{{The VMC survey: LV. The coherent expansion of the SMC},}
  \aap, 710, L20, \dodoi{10.1051/0004-6361/202659431}

\bibitem[{P. {Virtanen} {et~al.}(2020){Virtanen}, {Gommers}, {Oliphant},
  {Haberland}, {Reddy}, {Cournapeau}, {Burovski}, {Peterson}, {Weckesser},
  {Bright}, \& et~al.}]{2020NaMet..17..261V}
{Virtanen}, P., {Gommers}, R., {Oliphant}, T.~E., {et~al.} 2020,
  \bibinfo{title}{{SciPy 1.0: fundamental algorithms for scientific computing
  in Python},} Nature Methods, 17, 261, \dodoi{10.1038/s41592-019-0686-2}

\bibitem[{P. {Zivick} {et~al.}(2021){Zivick}, {Kallivayalil}, \& {van der
  Marel}}]{2021ApJ...910...36Z}
{Zivick}, P., {Kallivayalil}, N., \& {van der Marel}, R.~P. 2021,
  \bibinfo{title}{{Deciphering the Kinematic Structure of the Small Magellanic
  Cloud through Its Red Giant Population},} \apj, 910, 36,
  \dodoi{10.3847/1538-4357/abe1bb}

\bibitem[{P. {Zivick} {et~al.}(2018){Zivick}, {Kallivayalil}, {van der Marel},
  {Besla}, {Linden}, {Koz{\l}owski}, {Fritz}, {Kochanek}, {Anderson}, {Sohn},
  \& et~al.}]{2018ApJ...864...55Z}
{Zivick}, P., {Kallivayalil}, N., {van der Marel}, R.~P., {et~al.} 2018,
  \bibinfo{title}{{The Proper Motion Field of the Small Magellanic Cloud:
  Kinematic Evidence for Its Tidal Disruption},} \apj, 864, 55,
  \dodoi{10.3847/1538-4357/aad4b0}

\end{thebibliography}

\end{CJK*}
\end{document}